\documentclass[10pt,conference,letterpaper]{IEEEtran}

\IEEEoverridecommandlockouts
\usepackage{cite}
\usepackage{amsmath,amssymb,amsfonts}
\usepackage{graphicx,color}
\usepackage{textcomp}
\usepackage{algorithm}
\usepackage{algorithmicx}
\usepackage{algpseudocode}
\usepackage{setspace}
\usepackage{bm}
\usepackage{xcolor}
\usepackage{tikz}
\usetikzlibrary{quantikz2}
\usepackage{float}
\usepackage{subcaption}
\usepackage[T1]{fontenc}
\usepackage{verbatim}
\usepackage{hyperref}
\usepackage{makecell}
\usepackage{booktabs}
\usepackage{array} 
\usepackage{amsthm}
\usepackage{graphbox} 
\usepackage{adjustbox}
\usepackage{balance}
\usepackage{multirow}
\usepackage[capitalize]{cleveref}
\usepackage{footnote}
\usepackage{bm}
\usepackage{threeparttable}
\usepackage{anyfontsize} 

\usepackage{lipsum}
\usepackage[table]{xcolor}
\usepackage{colortbl}
\usepackage{nicematrix}
\usepackage[usestackEOL]{stackengine}
\usepackage{tikz}
\usetikzlibrary{shapes.geometric, positioning, arrows.meta, fit, backgrounds}

\newtheorem{prop}{Proposition}
\newtheorem{theo}{Theorem}
\newtheorem{lem}{Lemma}
\newtheorem{cor}{Corollary}
\theoremstyle{remark}

\theoremstyle{definition}
\newtheorem{defin}{Definition}

\newtheorem*{remark}{Remark}

\newtheorem*{prob}{Research Problem}

\newtheorem{obs}{Observation}

\def\BibTeX{{\rm B\kern-.05em{\sc i\kern-.025em b}\kern-.08em
    T\kern-.1667em\lower.7ex\hbox{E}\kern-.125emX}}

\usepackage{balance}

\usepackage{tikz}
\usetikzlibrary{positioning,arrows.meta,shapes.geometric}
\usepackage{xcolor}
\usepackage{amsmath}
\usepackage{amssymb}

\usepackage{caption}
\usepackage{caption}

\begin{document}

\title{Control-Plane Configuration of Entanglement Scheduling via Graph Coloring}

\author{Si-Yi Chen, Marcello~Caleffi 
 and Angela~Sara~Cacciapuoti %
    \thanks{The authors are with the \href{www.quantuminternet.it}{www.QuantumInternet.it} research group, University of Naples Federico II, Naples, 80125 Italy. \textit{Corresponding author: Angela Sara Cacciapuoti (e-mail: angelasara.cacciapuoti@unina.it).}}
    \thanks{This work has been funded by the European Union under Horizon Europe ERC-CoG grant QNattyNet, n.101169850. Views and opinions expressed are however those of the author(s) only and do not necessarily reflect those of the European Union or the European Research Council Executive Agency. Neither the European Union nor the granting authority can be held responsible for them.}
    }


\maketitle
\begin{abstract}
Entanglement in quantum networks is an inherently stateful, volatile and non-local resource, making its scheduling fundamentally different from classical scheduling. This paper studies a control-plane configuration problem underlying entanglement scheduling: how the control plane should partition a multipartite entanglement resource into scheduling domains before request-level scheduling and operation sequencing take place. To this aim, we introduce a graph-coloring framework in which the number of colors $k$ acts as a control-plane parameter that configures the entanglement graph induced by a distributed graph state. Through Multipartite Entanglement Complementation, each choice of $k$ yields a complement inter-graph that determines the available remote entanglement connections. We show that $k$ simultaneously governs three scheduling dimensions: (1) network concurrency, lower-bounded by the maximum induced matching of the complement inter-graph; (2) reconfiguration capacity, given by the edge count of the complement inter-graph; and (3) fidelity, affected by the multiplicative propagation of Pauli noise through all qubits. Simulations over entanglement-induced graphs with different chromatic numbers and densities reveal a non-monotonic three-way trade-off among these metrics. The results characterize principled trade-offs for selecting $k$ according to topology density, noise regime, and scheduling priority, establishing graph coloring as a quantum-native control-plane primitive for entanglement scheduling.
\end{abstract}


\maketitle

\section{Introduction}
\label{sec:1}

In the Quantum Internet~\cite{CalCac-26,DieVicBla-26,KozWehVan-23,DahSkrCoo-19,CacCalIll-25,KozWeh-19,Van-14,YuPerPhi-25,DelIulVan-25,WehElkHan-18,CacCalTaf-20,VisDiaKau-25,BeaJirGau-25,IllCalMan-22}, entanglement is the resource to be scheduled: network services are enabled when suitable entangled states are available, configured, and consumed by the corresponding protocols. This makes quantum-network scheduling fundamentally different from classical-network scheduling, where control decisions are made over information units that can be copied, buffered, and forwarded across a relatively stable topology. In quantum networks, scheduling operates over entanglement itself, a non-local, stateful, and volatile resource that must be generated, stored, transformed, consumed, and refreshed over time and across nodes. Therefore, scheduling cannot be reduced to selecting requests over a fixed set of links. The control plane must first reason about how entanglement resources are structured and made available before request-level scheduling takes place.

This paper studies such a control-plane configuration problem. We consider quantum-network settings in which a distributed multipartite entangled state is shared among network nodes, by inducing an entanglement graph $G$. In this graph, vertices represent qubits held at network nodes, while edges represent entanglement relationships induced by the shared graph state. Unlike the physical connectivity graph, this entanglement graph is a reconfigurable resource: local operations can transform the underlying connectivity pattern without re-establishing physical links. This raises a basic scheduling question: how should the control plane partition and configure the entanglement graph so that the resulting scheduling behavior is predictable, tunable, and aligned with the network objective?

Existing quantum-network scheduling approaches typically address later stages of the scheduling pipeline. Request-level schedulers~\cite{CicConPas-21,NiHoCla-25} decide which entanglement demands to serve in a given time window, while operation-level schedulers~\cite{WangLiXue-23,ElmGavMan-25,ChaKauSes-24,BeaJirGau-25} order the swapping, purification, measurement, or program-execution steps needed to realize accepted demands. In both cases, the entanglement structure exposed to the scheduler is treated as an input. The configuration of that structure is therefore a missing control-plane step.
We address this step by introducing graph coloring as a control-plane knob for entanglement scheduling.

Specifically, a proper $k$-coloring partitions the vertices of $G$ into $k$ independent color classes. 
The number of colors $k$ therefore determines the granularity of the scheduling partition. Once a coloring is selected, Multipartite Entanglement Complementation (MEC)~\cite{CheCacCal-26-2,CheCacCal-25-QCE,ManPat-23,HeiDurEis-06,CheIllCac-24,CheIllCac-24-QCE,HahPapEis-19,CheCacCal-26} can be applied to transform the colored graph state into a complement inter-graph $\tilde{G}_k$, where links are created only between vertices belonging to different color classes and not already connected in $G$. Thus, different choices of $k$ induce different reconfigured entanglement structures, and hence different scheduling envelopes.
 
Through this coloring lens, $k$ becomes more than a graph-theoretic parameter: it acts as a control-plane handle for three scheduling-relevant dimensions, formally defined in Sec.~\ref{sec:3.1}. First, it affects network concurrency by shaping which remote entanglement links can be activated in parallel. Second, it determines reconfiguration capacity by controlling the pool of remote links that can be provisioned after the graph-state transformation. Third, it impacts fidelity because the coloring determines the size of the control system involved in MEC and therefore the noise propagated to the target entangled state.

These effects are coupled. Larger values of $k$ may expose more reconfigurable remote links and improve concurrency in dense regimes, but they also increase the control system involved in the graph-state transformation, tightening the fidelity budget. Smaller values of $k$ may reduce control overhead and, in sparse regimes, yield larger induced matchings, but at the cost of a smaller reconfiguration space. Selecting $k$ is therefore the control-plane trade-off characterized in this work: it determines how topology density, noise regime, and scheduling priority are balanced before request-level scheduling.

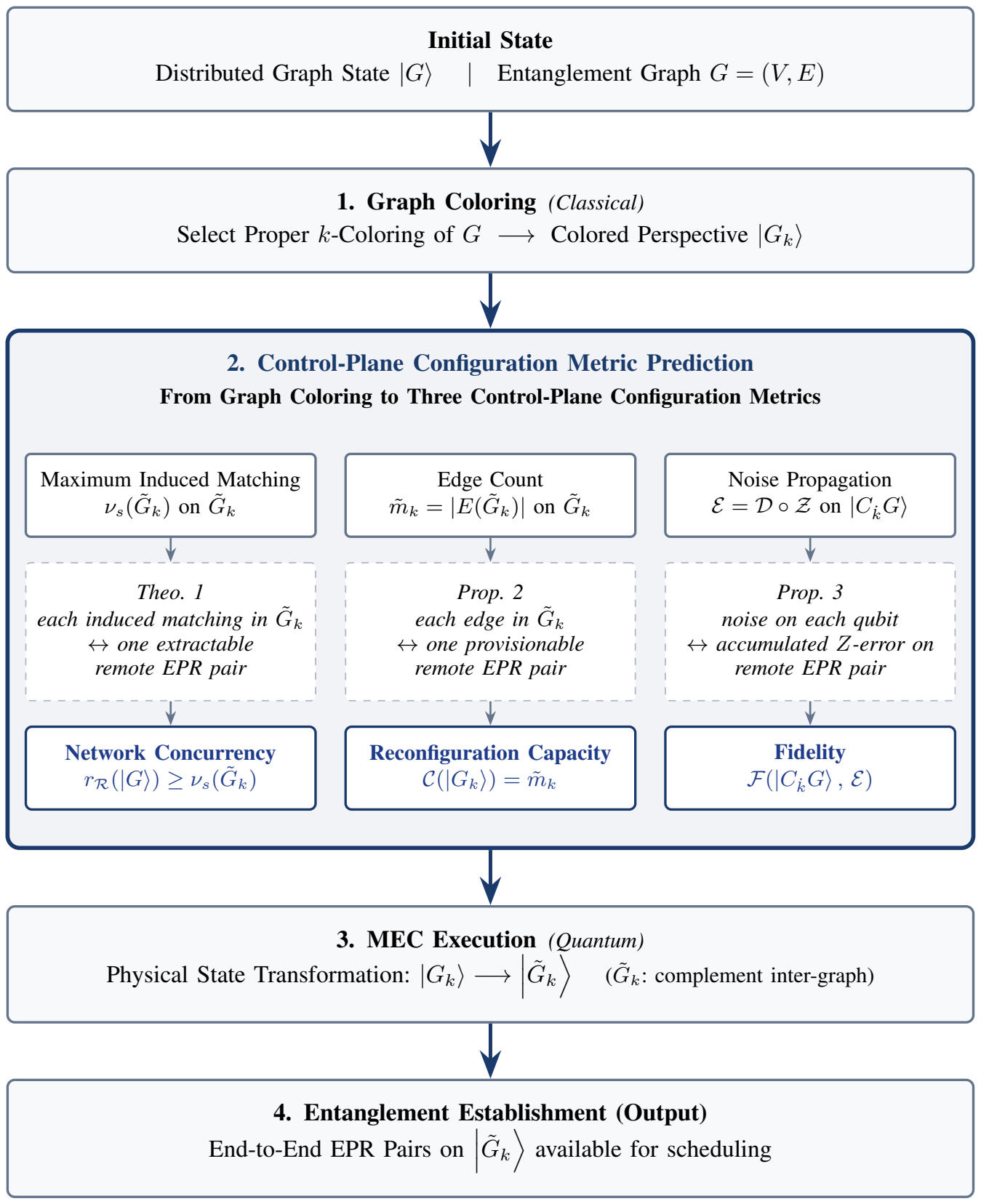
\begin{figure}[!t]
\centering
\definecolor{NavyBlue}{HTML}{1A3A6B}
\definecolor{SlateGray}{HTML}{64748B}
\definecolor{WarmGray}{HTML}{F8FAFC}
\definecolor{BorderGray}{HTML}{CBD5E1}
\definecolor{SteelFill}{HTML}{EEF2FF}
\definecolor{OutputFill}{HTML}{DBEAFE}
\definecolor{OutputText}{HTML}{1E3A8A}
\definecolor{Amber}{HTML}{B45309}
\definecolor{LightGray}{HTML}{F1F3F6}
\definecolor{MidGray}{HTML}{64748B}
\resizebox{0.495\textwidth}{!}{  
\begin{tikzpicture}[
node distance=1.0cm,  
auxbox/.style={rectangle, draw=SlateGray, line width=1.0pt,
    rounded corners=3pt, minimum width=14.0cm,  
    align=center, font=\normalsize, inner sep=0.35cm,  
    fill=LightGray!50, text=black},
term/.style={auxbox, text=black, draw=SlateGray, line width=1.0pt, fill=LightGray!50,},
corenode/.style={rectangle, draw=NavyBlue, line width=1.7pt,
    rounded corners=5pt, fill=LightGray,
    minimum width=14.0cm, minimum height=7.5cm},  
graphtheory/.style={rectangle, draw=SlateGray, line width=1.0pt,
    rounded corners=2pt, fill=white,
    minimum width=4.2cm, minimum height=1.2cm,  
    align=center, font=\small, inner sep=0.15cm, text=black},
mapping/.style={rectangle, draw=SlateGray!50, line width=0.55pt, dashed,
    rounded corners=2pt, fill=white,
    minimum width=4.2cm, minimum height=2.0cm,  
    align=center, font=\small\itshape, inner sep=0.15cm, text=black},
outputbox/.style={rectangle, draw=NavyBlue, line width=1.0pt,
    rounded corners=2.5pt, fill=white,
    minimum width=4.2cm, minimum height=1.2cm,
    align=center, font=\small\bfseries,
    text=OutputText, inner sep=0.15cm},
arrow/.style={-{Stealth[scale=1.2]}, line width=1.5pt, draw=NavyBlue},  
smallarrow/.style={-{Stealth[scale=0.9]}, line width=0.8pt, draw=SlateGray}
]

\node[term] (initial) {
    \textbf{Initial State} \\[0.05cm]
    Distributed Graph State $\ket{G}$
    \quad$|$\quad
    Entanglement Graph $G = (V, E)$
};

\node[auxbox, below=0.8cm of initial] (coloring) {  
    \textbf{1.\enspace Graph Coloring}\enspace
    {\small\color{black}\textit{(Classical)}} \\[0.05cm]
    Select Proper $k$-Coloring of $G$
    \;$\longrightarrow$\;
    Colored Perspective $\ket{G_k}$
};

\node[corenode, below=0.8cm of coloring] (metrics_container) {};

\node[anchor=north, align=center, yshift=-0.25cm] at (metrics_container.north) {
    {\color{NavyBlue}\textbf{2.\enspace Control-Plane Configuration Metric Prediction}}
     \\[0.05cm]
    {\color{black}\small\bfseries From Graph Coloring to Three Control-Plane Configuration Metrics}
};

\node[graphtheory, below=1.8cm of metrics_container.north] (b2_top) {  
    Edge Count \\[0.03cm]
    $\tilde{m}_k = |E(\tilde{G}_k)|$ on $\tilde{G}_k$
};
\node[mapping, below=0.35cm of b2_top] (b2_mid) {  
    Prop.~\ref{prop:ctildem} \\[0.04cm]
    each edge in $\tilde{G}_k$ \\
    $\leftrightarrow$ one provisionable \\
    remote EPR pair
};
\node[outputbox, below=0.35cm of b2_mid] (b2_bot) {
    Reconfiguration Capacity \\[0.03cm]
    $\mathcal{C}(\ket{G_k}) = \tilde{m}_k$
};
\draw[smallarrow] (b2_top) -- (b2_mid);
\draw[smallarrow] (b2_mid) -- (b2_bot);

\node[graphtheory, left=0.4cm of b2_top] (b1_top) {  
    Maximum Induced Matching \\[0.03cm]
    $\nu_s(\tilde{G}_k)$ on $\tilde{G}_k$
};
\node[mapping, below=0.35cm of b1_top] (b1_mid) {
    Theo.~\ref{theo:optimal_lower_bound} \\[0.04cm]
    each induced matching in $\tilde{G}_k$ \\
    $\leftrightarrow$ one extractable \\
    remote EPR pair
};
\node[outputbox, below=0.35cm of b1_mid] (b1_bot) {
    Network Concurrency \\[0.03cm]
    $r_{\mathcal{R}}(\ket{G}) \geq \nu_s(\tilde{G}_k)$
};
\draw[smallarrow] (b1_top) -- (b1_mid);
\draw[smallarrow] (b1_mid) -- (b1_bot);

\node[graphtheory, right=0.4cm of b2_top] (b3_top) {
    Noise Propagation \\[0.03cm]
    $\mathcal{E} = \mathcal{D} \circ \mathcal{Z}$ on $\ket{C_{\dot{k}}G}$
};
\node[mapping, below=0.35cm of b3_top] (b3_mid) {
    Prop.~\ref{prop:noise2_maps} \\[0.04cm]
    noise on each qubit \\
    $\leftrightarrow$ accumulated $Z$-error on \\
    remote EPR pair
};
\node[outputbox, below=0.35cm of b3_mid] (b3_bot) {
    Fidelity \\[0.03cm]
    $\mathcal{F}(\ket{C_{\dot{k}}G},\,\mathcal{E})$
};
\draw[smallarrow] (b3_top) -- (b3_mid);
\draw[smallarrow] (b3_mid) -- (b3_bot);

\node[auxbox, below=0.8cm of metrics_container] (mec) {  
    \textbf{3.\enspace MEC Execution}\enspace
    {\small\color{black}\textit{(Quantum)}} \\[0.05cm]
    Physical State Transformation:
    $\ket{G_k} \longrightarrow \ket{\tilde{G}_k}$
    \quad{\small($\tilde{G}_k$: complement inter-graph)}
};

\node[term, below=0.8cm of mec] (establish) {  
    \textbf{4.\enspace Entanglement Establishment (Output)} \\[0.05cm]
    End-to-End EPR Pairs on $\ket{\tilde{G}_k}$ available for scheduling
};

\draw[arrow] (initial) -- (coloring);
\draw[arrow] (coloring) -- (metrics_container);
\draw[arrow] (metrics_container) -- (mec);
\draw[arrow] (mec) -- (establish);

\end{tikzpicture}
}
\caption{The control-plane configuration framework. Step~1 (classical) selects a $k$-coloring. Step~2 predicts the three scheduling metrics in parallel via graph-theoretic quantities and noise propagation. Step~3 (quantum) applies MEC to realize $\ket{\tilde{G}_k}$. Step~4 establishes the scheduled connections.}
\hrulefill
\label{fig:scheduling-flowchart}
\end{figure}

Fig.~\ref{fig:scheduling-flowchart} summarizes the proposed pipeline. The control plane first selects a proper $k$-coloring of the entanglement graph and uses it to predict the scheduling-relevant metrics before any graph-state transformation is executed. MEC then realizes the selected reconfiguration, and the resulting state provides the remote EPR pairs available for scheduling.

The main contributions are as follows:
\begin{itemize}
\item We formulate entanglement scheduling as a control-plane configuration problem over a reconfigurable entanglement graph. In this formulation, the number of color classes $k$ acts as a single control knob that determines the granularity of the scheduling partition.
\item We show that each choice of $k$ induces a complement inter-graph $\tilde{G}_k$, whose structure determines two key scheduling quantities: network concurrency, lower-bounded by the maximum induced matching of $\tilde{G}_k$, and reconfiguration capacity, given by its edge count.
\item We quantify the fidelity impact of $k$ by analyzing the noise propagated through the $\dot{k}$-qubit control system required by MEC, with $\dot{k}=k+(k \bmod 2)$. This exposes a three-way trade-off between concurrency, capacity, and fidelity.
\item Through noise-aware simulations over graph topologies with different densities and chromatic numbers, we show that this trade-off is non-monotonic and derive guidelines for selecting $k$ according to topology density, noise regime, and scheduling priority.
\end{itemize}

\subsection{Related Work}
\label{sec:1.1}

Quantum-network scheduling has mainly been studied after the entanglement resource structure has been fixed. Request-level scheduling decides which end-to-end entanglement requests should be served within a time window. Early formulations introduced iterative scheduling algorithms with fairness-efficiency trade-offs~\cite{CicConPas-21}, while more recent learning-based approaches use deep reinforcement learning to improve fairness while preserving low-delay behavior~\cite{NiHoCla-25}. These works operate over a given set of available links or candidate paths.

A complementary line of work addresses operation-level scheduling, which orders the internal quantum-network operations needed to realize accepted requests. This includes scheduling swapping and purification operations~\cite{WangLiXue-23}, optimizing graph-state measurement orderings via path decompositions~\cite{ElmGavMan-25}, resource-constrained scheduling for distributed quantum programs~\cite{ChaKauSes-24}, and co-scheduling local program execution with network operations~\cite{BeaJirGau-25}. Despite their different objectives, these approaches assume that the entanglement structure to be used by the scheduler is already given.

Multipartite Entanglement Complementation (MEC)~\cite{CheCacCal-26-2} departs from this fixed-resource view by using a pre-distributed graph state to reshape the entanglement topology itself, enabling EPR-pair extraction without relying on multi-hop swapping. However, MEC operates under a fixed coloring of the graph state. The number of color classes $k$ is therefore treated as an input rather than as a control-plane decision. This leaves open how the choice of $k$ shapes the scheduling envelope induced by the reconfigured entanglement graph.

This paper fills this gap by making graph coloring a control-plane configuration variable. Rather than proposing a request-selection or operation-sequencing algorithm, we characterize the resource-shaping step that precedes both: selecting $k$ to configure the entanglement graph before scheduling decisions are made.

\begin{figure*}[t]
    \centering
    \subfloat[Control-plane instantiation]{%
        \includegraphics[width=0.415\linewidth]{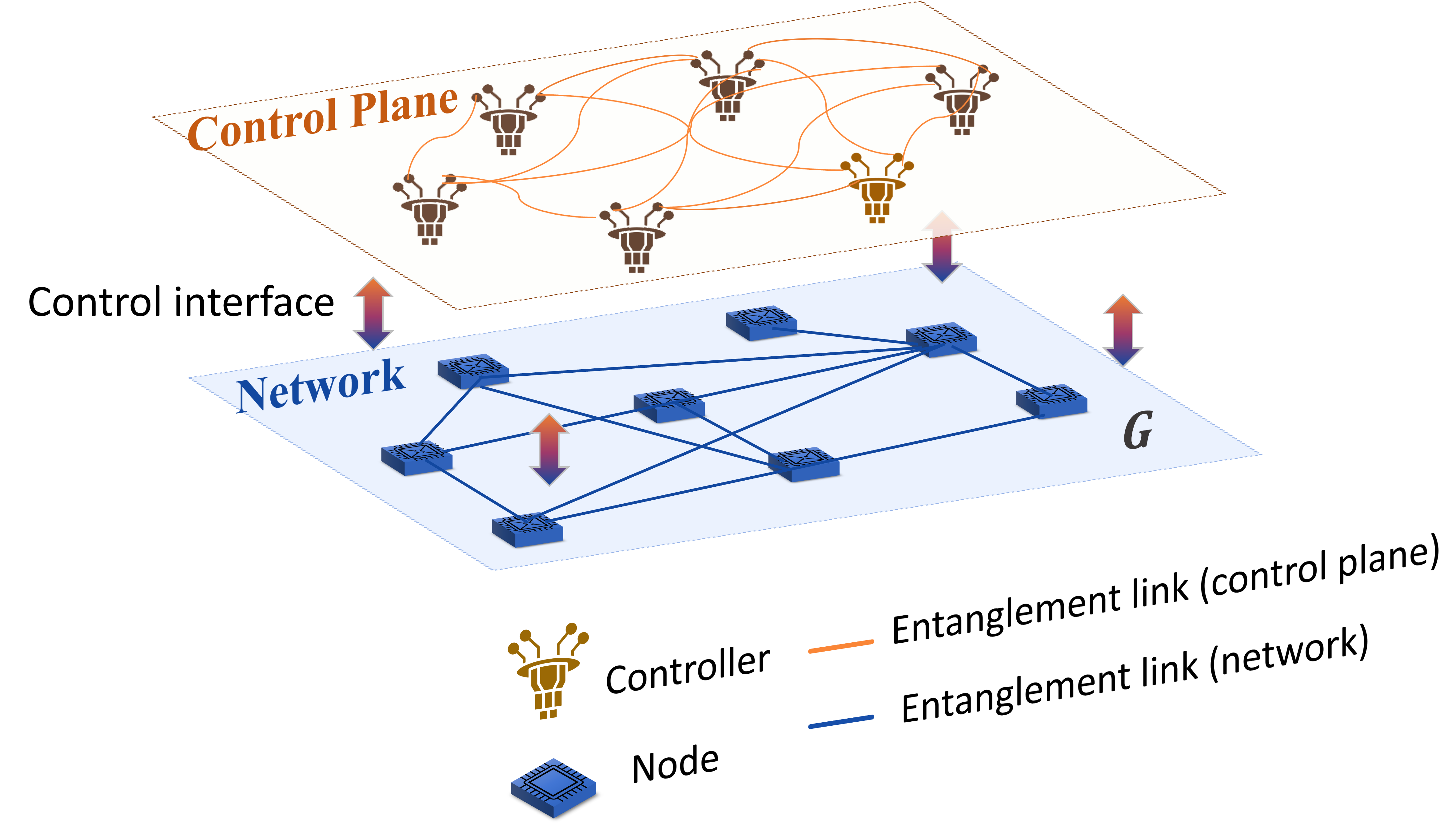}%
        \label{fig:scheduling.1}
    }
    \hfill
    \subfloat[Graph coloring among network nodes]{%
        \includegraphics[width=0.57\linewidth]{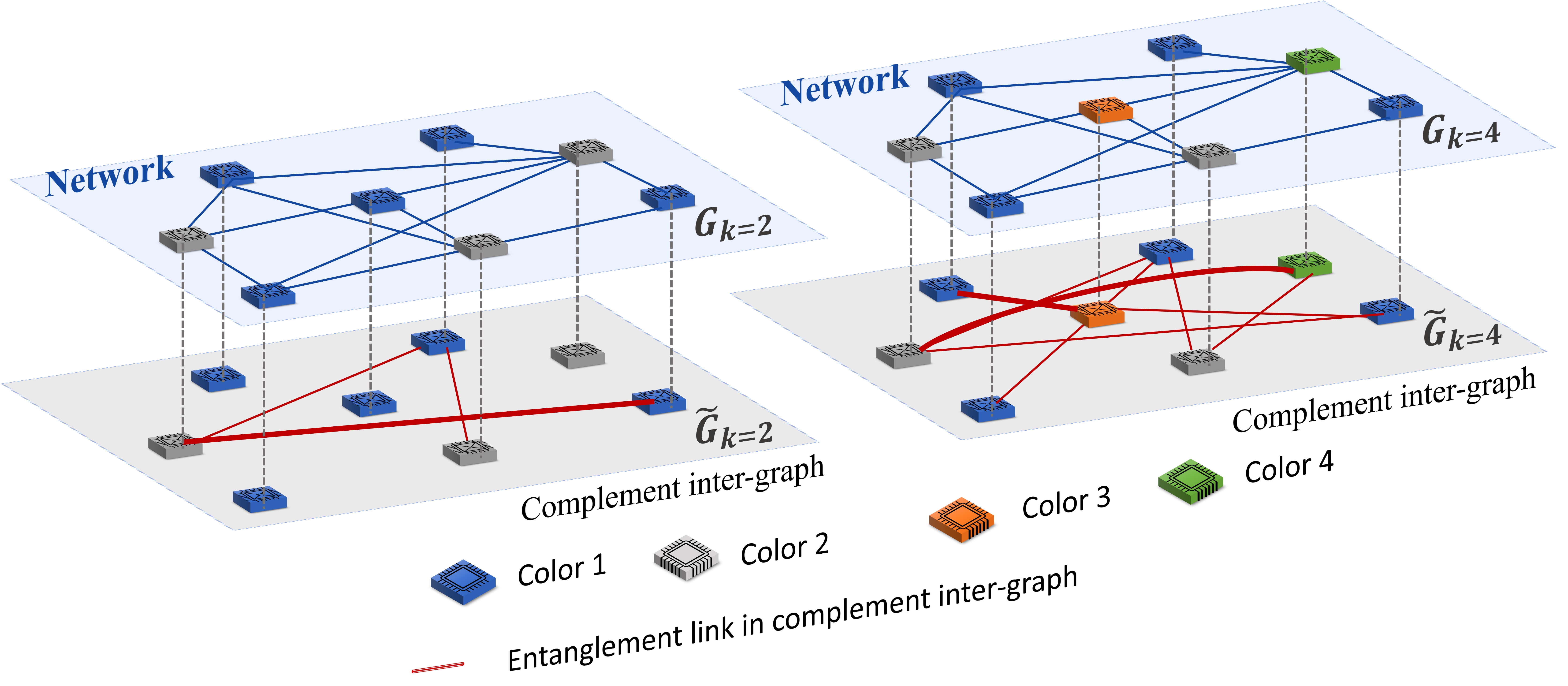}%
        \label{fig:scheduling.2}
    }
    \caption{Control-plane configuration of the entanglement resource. (a) The control plane, composed of controllers, orchestrating network nodes that hold the node qubits. (b) Two proper colorings of the same entanglement graph among network nodes, $k=2$ and $k=4$. 
    }
    \label{fig:scheduling}
    \hrulefill
\end{figure*}

\section{Preliminaries}
\label{sec:2}

\subsection{Quantum Architecture}
\label{sec:2.1}


Quantum-network architectures generally organize the network into multiple tiers~\cite{CalCac-26,CacCalIll-25,DieVicBla-26,KozWehVan-23,DahSkrCoo-19,KozWeh-19,Van-14,YuPerPhi-25,DelIulVan-25,WehElkHan-18,CacCalTaf-20}, with varying tier counts; a control plane, responsible for configuring the entanglement resource, is a vital element among them. The decisions that configure the network's entanglement state are thereby decoupled from the physical operations that realize them. Irrespective of how many tiers a given architecture instantiates, the configuration decision studied in this paper -- the selection of $k$ -- is, by construction, exercised above the physical resource and precedes request-level scheduling.

For concreteness, Fig.~\ref{fig:scheduling.1} depicts a control plane composed of controllers, which exercise global oversight and orchestration of the network nodes holding the physical qubits. In this work, the control plane exercises its reconfiguration function by applying the MEC protocol (Sec.~\ref{sec:2.3}) to a pre-distributed graph state across the network nodes.

\subsection{Graph Coloring}
\label{sec:02.2}
A proper $k$-coloring $f_{(k)}$ of a graph $G=(V, E)$ partitions $V$ into $k$ independent sets $C= \{ C_1, \dots, C_k \}$, called color classes, such that no edge of $G$ connects two vertices of the same color classes. We denote the resulting colored graph by $G_k=(V, E, C)$. 
The smallest possible $k$ is the chromatic number $\chi(G)$; in this work we consider all $k$ in the range $\chi(G) \leq k \leq |V|$. In this paper, MEC transforms $G_k$ into its \textit{complement inter-graph} (as defined in Def.~\ref{def:complement-inter-graph}), whose structure directly determines key control-plane configuration metrics.

\begin{defin}[\textbf{Complement Inter-Graph}]
    \label{def:complement-inter-graph}
    The complement inter-graph $\tilde{G}_k$ of $G_k$ has vertex set $V$. Two vertices $u,v$ are adjacent in $\tilde{G}_k$ if and only if they belong to different color classes and are not adjacent in $G_k$.
\end{defin}

In contrast to the standard complement graph, the complement inter-graph is defined with respect to a specific $k$-coloring. A fixed graph allows numerous values of $k$, correspondingly producing different complement inter-graph, as shown in Fig.~\ref{fig:scheduling.2}. 
Notably, two structural features of $\tilde{G}_k$ are of particular relevance to scheduling. First, its edge set $E(\tilde{G}_k)$ represents all cross-class node pairs that become directly adjacent after MEC (Sec.~\ref{sec:2.3}). Second, a set of vertex-disjoint edges in 
$\tilde{G}_k$ with no edges between them forms an \emph{induced matching}; the size of the largest such matching is denoted $\nu_s(\tilde{G}_k)$. As will be formalized in Sec.~\ref{sec:4}, the edge count of $\tilde{G}_k$ and its maximum induced matching are intimately related to the reconfiguration capacity and network concurrency of the scheduling partition.


\subsection{Multipartite Entanglement Complementation (MEC)}
\label{sec:2.3}

MEC~\cite{CheCacCal-26-2}  transforms a $k$-colored graph state $G_k$ into the state $\ket{\tilde{G}_k}$ corresponding to its complement inter-graph $\tilde{G}_k$. The transformation proceeds in two steps:
\begin{equation}
    \label{eq:CG}
    \ket{G_k}
    \xrightarrow[ ]{\text{introduce } \mathit{C}_{\dot{k}}}
    \ket{\mathit{C}_{\dot{k}}G}
    \xrightarrow[ ]{X\text{-measurement on } \mathit{C}_{\dot{k}}}
    \ket{\tilde{G}_k}
\end{equation} 
Where $\mathit{C}_{\dot{k}}=\{c_1, . . . , c_{\dot{k}}\}$ is a control system of $\dot{k}$ qubits, with $\dot{k} = k + (k \bmod 2)$.

In this work, we integrate and execute MEC into the quantum architecture. Specifically, $\dot{k}$ controllers manage the control system $\mathit{C}_{\dot{k}}$ of \textit{control qubits} $\{c_1, . . . , c_{\dot{k}}\}$, while network nodes hold the \textit{node qubits} $\{v_1, . . . , v_n\}$ forming $G_k$. In the intermediate state $\ket{\mathit{C}_{\dot{k}}G}$, the control qubits form a complete graph, with each control qubit $c_i$ connected to every node qubit $\forall v \in C_i$ in color class $C_i$; the node qubits induce $G_k$.

After the $X$-measurements on control qubits $\{c_1, \dots, c_{\dot{k}}\}$, the network node subgraph becomes $\tilde{G}_k$: cross-class non-edges of $G_k$ become edges, while intra-class edges are eliminated. When only a specific remote pair $(s,d)$ is requested, the control plane can first apply $Z$-measurements to all other node qubits to isolate the pair, reducing the subsequent noise analysis to a tractable propagation chain (see Sec.~\ref{sec:4.3}).

\section{Research Problem}
\label{sec:3}

\subsection{Control-Plane Configuration Metrics}
\label{sec:3.1}


\noindent Each control-plane configuration -- a choice of $k$ together with a corresponding proper coloring of $G$ -- determines an envelope of scheduling possibilities that a downstream scheduler would inherit as given, before any request-level scheduling decision is made. We characterize this envelope along three structural dimensions: the pool of remote EPR pairs that the configured resource makes available, the number of such pairs the resource can support simultaneously, and the fidelity of the resulting entangled states.

\begin{defin}[Reconfiguration capacity $\mathcal{C}$]
\label{def:reconfiguration-capacity}
The \emph{reconfiguration capacity} $\mathcal{C}(\ket{G})$ is the total number of distinct remote node pairs for which an entanglement link can be provisioned from $\ket{G}$. It quantifies the size of the pool from which remote requests can be served.
\end{defin}

\begin{defin}[Network concurrency $r_\mathcal{R}$]
\label{def:rR}
The \emph{network concurrency} $r_\mathcal{R}(\ket{G})$ captures the \emph{remote request concurrency}, i.e., the number of EPR pairs that can be simultaneously established between remote nodes from $\ket{G}$. It measures the network's instantaneous throughput for non-local requests.
\end{defin}


\begin{defin}[Fidelity $\mathcal{F}$]
\label{def:fidelity-degradation}
For a target remote node pair $(s,d)$, the \emph{fidelity} $\mathcal{F}(\ket{G}, \mathcal{E})$ is the fidelity of the Bell pair extracted between $s$ and $d$ from $\ket{G}$, under a noise model $\mathcal{E}$ acting on each qubit.
\end{defin}

\subsection{Problem Formulation}
\label{sec:3.2}


In this work, graph coloring is not an offline mathematical abstraction but a control primitive. 
We stress that $(r_{\mathcal{R}}, \mathcal{C}, \mathcal{F})$ are properties of the configured resource $\ket{\tilde{G}_k}$ itself, predictable at the control plane before any scheduling policy is applied -- not outcomes of a specific scheduling algorithm.


\begin{prob}
Given a graph state $\ket{G}$ distributed across $n$ network nodes, let $G=(V,E)$ with $n=|V|$ be its corresponding entanglement graph. The control plane selects a proper $k$-coloring of $G$ and applies MEC, yielding $\ket{\tilde{G}_k}$. The goal is to characterize the achievable region of $(r_\mathcal{R}, \mathcal{C}, \mathcal{F})$ as a function of $k$, and to determine bounds relating these metrics to the graph topology, the coloring number, and the dominant noise model. Formally:
\begin{enumerate}
    \item[i)] how does $r_\mathcal{R}$ scale with $k$ and the structure of $G$?
    \item[ii)] how does $\mathcal{C}$ depend on the color‑class partition?
    \item[iii)] how does $\mathcal{F}$ vary with $k$ under a noise model $\mathcal{E}$?
\end{enumerate}
Since no single $k$ simultaneously optimises all three metrics across all graph densities and noise regimes, the result is a trade‑off characterisation that guides the control plane in selecting $k$ according to the prevailing scheduling priority.
\end{prob}

\section{Theoretical Analysis}
\label{sec:4}

This section analyzes the three control-plane configuration metrics defined in Sec.~\ref{sec:3.1}. Sec.~\ref{sec:4.1} relates network concurrency to the maximum induced matching problem (Prop.~\ref{prop:vel}) and derives a lower bound on remote request concurrency (Theo.~\ref{theo:optimal_lower_bound}). Sec.~\ref{sec:4.2} quantifies reconfiguration capacity as a function of $k$ (Prop.~\ref{prop:ctildem}), and Sec.~\ref{sec:4.3} analyzes fidelity under composite noise $\mathcal{E}$ (Prop.~\ref{prop:noise2_maps}).

\subsection{Network concurrency under $k$-coloring}
\label{sec:4.1}

In the entanglement graph $G$ corresponding to $\ket{G}$, each edge -- referred to as an entanglement link -- represents a CZ interaction between qubits and indicates the ``possibility'' of extracting an EPR pair between the two endpoint nodes.
It is known that EPR pairs can serve communication requests via quantum teleportation. The number of simultaneously extractable EPR pairs therefore bounds the number of requests that can be served in parallel.

\subsubsection{Neighbor Requests Concurrency}
\label{sec:4.1.1}
We first consider neighbor requests as a warm-up. We use $r_{\mathcal{N}}$ to denote neighbor request concurrency, i.e., the number of EPR pairs that can be simultaneously established between \textit{neighbor} nodes in graph state $\ket{G}$.
A set of simultaneously extractable EPR pairs between neighboring nodes corresponds to a set of edges in $G$ that are pairwise non-adjacent and not connected by any other edge -- precisely an induced matching. Selecting a maximum induced matching and performing $Z$-measurement on the remaining qubits yields a graph consisting entirely of isolated EPR pairs, each of which can be extracted independently. Hence, the size of a maximum induced matching provides a lower bound on $r_{\mathcal{N}}$.

\begin{prop}
    \label{prop:vel}
    Given a graph state $\ket{G}$, the neighbor request concurrency $r_\mathcal{N}$ is lower-bounded by the maximum induced matching in its corresponding graph $G$. Formally,
    \begin{equation}
    \label{eq:prop_vel}
    r_\mathcal{N}(\ket{G}) \geq \nu_s(G).
    \end{equation}
    \begin{IEEEproof}
    Let $M$ be a largest induced matching in $G$. Performing $Z$-measurements on all vertices not involved in $M$, this leaves a graph consisting of $|M|$ isolated edges, each of which yields an extractable EPR pair. Hence $r_\mathcal{N}(\ket{G}) \geq |M| = \nu_s(G)$.
    \end{IEEEproof}
\end{prop}

\subsubsection{Remote Requests Concurrency}
\label{sec:4.1.2}
We now turn to remote requests, which are the main focus of this work. 
After a graph state is distributed among network nodes, we reconfigure the entanglement graph to create links between previously non-adjacent (remote) network nodes, and then extract as many EPR pairs from the reconfigured state as possible.

Since maximum induced matching on $G$ captures neighbor concurrency, the remote analogue would be maximum induced matching on its standard complement graph $\bar{G}$. However, directly transforming $\ket{G}$ into $\ket{\bar{G}}$ via local operation is NP-hard in general~\cite{DahHelWeh-20}. Multipartite Entanglement Complementation (MEC)~\cite{CheCacCal-26-2} sidesteps this hardness by exploiting a pre-existing $k$-coloring: MEC can achieve such a transformation from $\ket{G}$ -- corresponding to a $k$-color graph $G_k$ with proper coloring $f_{(k)}$ -- to its complement inter-graph state $\ket{\tilde{G}_k}$, rather than the full complement graph state $\ket{\bar{G}}$.  
Recall that the complement inter-graph $\tilde{G}_k$ depends on the chosen proper coloring $f_{(k)}$. 
Let $F(G)$ be the set of all proper colorings of $G$, allowing any $k \in [\chi(G), |V|]$. For a given coloring $f_{(k)} \in F(G)$, we denote by $\tilde{G}_k$ for the resulting complement inter-graph. Different colourings may yield structurally different $\tilde{G}_k$, which in turn affect the extractable remote EPR pairs in parallel.

\begin{lem}
    \label{lem:re-tilde}
    Let $\ket{G}$ be a graph state with corresponding graph $G$, and let $f_{(k)}$ be a proper $k$-colouring of $G$. Then the remote request concurrency satisfies    
    \begin{equation}
    \label{eq:lem_re-tilde}
        r_\mathcal{R}(\ket{G}) \geq \nu_s(\tilde{G}_k).
    \end{equation}
    where $\tilde{G}_k$ is the complement inter-graph induced by $f_{(k)}$.
    \begin{IEEEproof}
    Applying MEC~\cite{CheCacCal-26-2}  with colouring $f_{(k)}$ yields the complement inter-graph state $\ket{\tilde{G}_k}$. Selecting a maximum induced matching in $\tilde{G}_k$ and performing $Z$-measurement on the remaining qubits yields $\nu_s(\tilde{G}_k)$ independent EPR pairs between remote nodes. Hence $r_\mathcal{R}(\ket{G}) \geq \nu_s(\tilde{G}_k)$.
    \end{IEEEproof}
\end{lem}

\begin{theo}
    \label{theo:optimal_lower_bound}
    For a graph state $\ket{G}$ with corresponding graph $G$, let $F(G)$ be the set of all proper colorings of $G$. The best achievable lower bound on the remote requests concurrency is obtained by maximizing $\nu_s(\tilde{G}_k)$ over $F(G)$. 
    Formally, if we denote this optimal lower bound by $r_\mathcal{R}^{\ell}\bigl(\ket{G}\bigr)$, then
    \begin{equation}
        \label{eq:theo:optimal_lower_bound}        r_\mathcal{R}^{\ell}\bigl(\ket{G}\bigr) \;=\; \max_{f_{(k)} \in F(G)} \nu_s(\tilde{G}_k).
    \end{equation}
    \begin{IEEEproof}
    By Lem.~\ref{lem:re-tilde}, each colouring $f_{(k)}$ yields the bound $r_\mathcal{R}(\ket{G}) \geq \nu_s(\tilde{G}_k)$. Taking the maximum over all proper colourings gives the best achievable guarantee.
    \end{IEEEproof}
\end{theo}

\begin{obs}
\label{ob:rR}
The refinement of a color class may either increase, preserve, or decrease the network concurrency of the graph state, depending on how coloring interacts with the complement structure of the graph. For a sparse entanglement graph, the complement is dense. A small $k$ (close to the chromatic number~$\chi$) produces large color classes; in the resulting complement inter-graph $\tilde{G}_k$, many complement edges lie within individual color classes. Although fewer edges remain in $\tilde{G}_k$, the resulting sparser structure reduces the interference between edges, enabling larger induced matchings and thereby boosting network concurrency. For a dense entanglement graph, the complement is sparse. A small $k$ in this regime traps the few available complement edges inside color classes, starving the complement inter-graph of cross-class connectivity. A larger $k$ relieves this by distributing adjacent network nodes across more classes, increasing concurrency. This will be confirmed in Sec.~\ref{sec:5.1}. 
\end{obs}

The maximum induced matching is used here as an exact graph-theoretic benchmark to characterize the best concurrency guarantee induced by a coloring. Computing it exactly over all admissible $k$-colorings is computationally demanding~\cite{OrlFinGor-08}. However, this cost is incurred only in the offline design-space exploration performed in this paper. In an operational control-plane, the same framework can be instantiated using greedy heuristics with known approximation guarantees for structured topologies  relevant to near-term deployments~\cite{DucManZit-05}, while preserving the control-plane interpretation of $k$ as a scheduling-domain knob.

\subsection{Reconfiguration Capacity under $k$-coloring}
\label{sec:4.2}

Reconfiguration capacity $\mathcal{C}$ specifically measures the total number of \textit{remote} entanglement connections that can be provisioned from $\ket{G_k}$. Analogous to the derivation of $r_{\mathcal{R}}$ in Sec.~\ref{sec:4.1}, the reconfiguration capacity can be quantified as the number of edges on the complement inter-graph $\tilde{G}_k$. Let $\ket{G_k}$ be a graph state with corresponding $k$-coloring graph $G_k$, applying MEC~\cite{CheCacCal-26-2} yields the complement inter-graph state $\ket{\tilde{G}_k}$, whose associated graph is $\tilde{G}_k$. 
Selecting any edge in $\tilde{G}_k$ and performing $Z$-measurement on the remaining qubits yields one remote entanglement connection. Hence the number of edges of $\tilde{G}_k$ gives the reconfiguration capacity on $\ket{G_k}$. 
        
As the complement inter-graph $\tilde{G}_k$ depends on the
chosen proper colouring $f_{(k)}$, we denote by $\tilde{m}_k$ the number of edges in resulting complement inter-graph $\tilde{G}_k$. Different colourings may yield $\tilde{G}_k$ of markedly different densities, which in turn affect the available provisioned remote EPR pairs.

\begin{prop}
    \label{prop:ctildem}
    Let $\ket{G_k}$ be a graph state with corresponding $k$-coloring graph $G_k=(V,E,C)$, where $C= \{ C_1, \dots, C_k \}$ and each color class $C_i$ has size $n_{C_i}$. Let $n=|V|$ and $m=|E|$. Then the reconfiguration capacity on $\ket{G_k}$ satisfies
    \begin{equation}
        \label{eq:prop:ctildem}
        \mathcal{C}(\ket{G_k}) = \tilde{m}_k, \quad
        \text{with} \; \; \tilde{m}_k = \frac{1}{2} \left( n^2 - \sum_{i=1}^{k} n_{C_i}^2 \right)-m.
    \end{equation}
    where $\tilde{m}_k$ is the number of edges in complement inter-graph $\tilde{G}_k$.
    \begin{IEEEproof}
        A complete graph on $n$ vertices has $n(n-1)/2$ edges. By Def.~\ref{def:complement-inter-graph}, $\tilde{G}_k$ excludes all $\sum_{i=1}^k n_{C_i}(n_{C_i}-1)/2$ internal edges and all $m$ edges of $G_k$. Subtracting these yields~\eqref{eq:prop:ctildem}.
    \end{IEEEproof}
\end{prop}

The reconfiguration capacity depends on the chosen proper coloring. Its maximum $\max_{f_{(k)} \in F(G)} \mathcal{C}(\ket{G_k})$ is achieved at $k=n$, where $\tilde{G}_k$ reduces to the standard complement graph and all remote pairs become available.

\begin{obs}
\label{ob:C}
From~\eqref{eq:prop:ctildem}, $\tilde{m}_k$ depends heavily on the color-class size distribution $\sum n^2_{C_i}$. Even for a fixed $k$, different colorings yield different values of this sum, resulting in distinct $\tilde{m}_k$. Consequently, as $k$ increases from $\chi(G)$ to $n$, the marginal change 
$\Delta \tilde{m}$ can be positive, negative, or zero depending on the specific coloring. Despite these local fluctuations, $\tilde{m}$ tends to increase with $k$ on average.
\end{obs}

\subsection{Fidelity under $k$-coloring}
\label{sec:4.3}

This section evaluates the fidelity of our proposed framework, where each qubit is subject to realistic noise conditions. The analysis accounts for depolarizing Pauli noise $\mathcal{D}$ and time-dependent dephasing noise $\mathcal{Z}$, consistent with the noise models adopted in recent quantum networking literature~\cite{MorWalDur-25,MazPelCac-26}.

The depolarizing noise model is defined as
\begin{equation}
    \label{eq:depolarizing}
    \mathcal{D}_{a}\rho = p\rho +\frac{1 - p}{4}\sum_{i = 0}^{3}\sigma_i^{({a})}\rho \sigma_i^{({a})}, 
\end{equation}
where $\sigma_0 = I$, $\sigma_{1} = \sigma_{x}$, $\sigma_{2} = \sigma_{y}$ and $\sigma_{3} = \sigma_{z}$; $\rho$ denotes the noiseless resource state and $p$ is the probability that the state remains unchanged.

The time-dependent dephasing noise model is defined as:
\begin{equation}
\label{eq:dephasing}
\mathcal{Z}_a\rho = (1 - q_a(t))\rho + q_a(t) Z_a \rho Z_a,
\end{equation}
where $q_a(t)$ denotes the time-dependent noise probability of the storage. In~\cite{MorWalDur-25},  $q_a(t) = \frac{1}{2}(1 - e^{-t/{T_a}})$, where $t$ is a certain time in the network, and $T_a$ is the dephasing time.

We consider that all the qubits in the initial graph state are subject to $\mathcal{E}_a=\mathcal{D}_a \circ \mathcal{Z}_a$, then an $n$-qubit noisy resource state is: $\mathcal{E}_1 \ldots \mathcal{E}_{n} \ket{G}\langle G|$, which is then manipulated into a noisy version of the desired target state.
To isolate the impact of the coloring parameter $k$ on fidelity quality, we analyze a canonical scenario: the fidelity of a single end-to-end Bell pair extracted between two designated network nodes, $s$ and $d$, consistent with the methodology in~\cite{MorWalDur-25}.
By Noisy Stabilizer Formalism (NSF)~\cite{MorDur-23}, noise on all measured qubits propagates to the target pair $(s,d)$ via a weight vector\footnote{\label{ft}For a fixed measurement sequence, $w_i$ depends on the topology and is analyzed for specific topologies in~\cite{MorDur-24};~\eqref{eq:fidelity2_weight_bell} is stated for general $w_i$.} $w=(w_\alpha, w_\beta, w_\gamma)$ counting $Z$-error contributions of each type (see App.~\ref{app:weight_k}).

We denote by $L_{z,\pm}^{(a)}$ and $L_{x,\pm}^{(a)}$ the projectors for Pauli-$Z$ and Pauli-$X$ measurements on qubit $a$, with outcome $\pm1$. We adopt the measurement sequence described in Sec.~\ref{sec:2.3}: first, $Z$-measurements on all node qubits except $s$ and $d$; then, $X$-measurements on all $\dot{k}$  control qubits. Let $c_s$ and $c_d$ denote the control qubits connected to the color classes containing $s$ and $d$, respectively. We re-index the unrelated node qubits (originally a subset of $\{v_1, \dots, v_n\}$) as $\{\mathbf{v}_3,\dots,\mathbf{v}_n\}$, using bold symbols to distinguish the re-ordered indexing from the original labeling. The control qubits are re-indexed as $\{c_s, c_d, \mathbf{c}_3,\dots,\mathbf{c}_{\dot{k}}\}$. 
While Def.~\ref{def:fidelity-degradation} is agnostic to the extraction technique, leveraging NSF and MEC, Prop.~\ref{prop:noise2_maps} below evaluates the final fidelity of the target Bell pairs under depolarizing and time-dependent dephasing noise using the coloring-dependent intermediate state $\ket{\mathit{C}_{\dot{k}}G}$, making the $k$-dependence explicit.
\begin{prop}
\label{prop:noise2_maps}
Consider a noisy graph state $\ket{\mathit{C}_{\dot{k}}G}$ where each qubit is independently affected by a composite noise channel $\mathcal{E}=\mathcal{D} \circ \mathcal{Z}$. Given a target remote network node pair $(s, d)$ requiring an EPR pair, let the measurement sequence be $M_z=\{L_{z,\pm}^{(\mathbf{v}_3)}, \dots,L_{z,\pm}^{(\mathbf{v}_n)}\}$ followed by $M_x=\{L_{x,\pm}^{(c_s)}, L_{x,\pm}^{(c_d)}, L_{x,\pm}^{(\mathbf{c}_3)}, \ldots, L_{x,\pm}^{(\mathbf{c}_{\dot{k}})}\}$. The fidelity of the resulting  EPR pair between $s$ and $d$ is:
\begin{equation}
\label{eq:fidelity2_weight_bell}
\mathcal{F}(\ket{\mathit{C}_{\dot{k}}G}, \mathcal{E})= \frac{1}{4} 
    \left(
    \begin{aligned}
        1&+p^{w_\alpha+w_\beta+1}\,\tilde p_s\,\tilde p_{c_d}\prod_{i=3}^{\dot k}\tilde p_{c_i} \\
        &+ p^{w_\alpha+w_\gamma+1}\,\tilde p_d\,\tilde p_{c_s}\prod_{i=3}^{\dot k}\tilde p_{c_i} \\
        &+p^{w_\beta+w_\gamma}\,\tilde p_s\,\tilde p_d\,\tilde p_{c_s}\,\tilde p_{c_d}
    \end{aligned}
    \right),
\end{equation}
where  $\tilde{p}_{a}=p \cdot e^{-t/{T_{a}}}$ for all $a \in \{s,d, c_s, c_d, \mathbf{c}_3, \dots, \mathbf{c}_{\dot{k}}\}$. 
\begin{IEEEproof}
Please refer to App.~\ref{app:weight_k} for the proof.
\end{IEEEproof}
\end{prop}

\begin{figure*}[t]
    \centering
    \subfloat[Network concurrency: 95$\%$ CIs for $\nu_s(\tilde{G}_k)$, aggregated across all $\chi$]{%
        \includegraphics[width=0.47\linewidth]{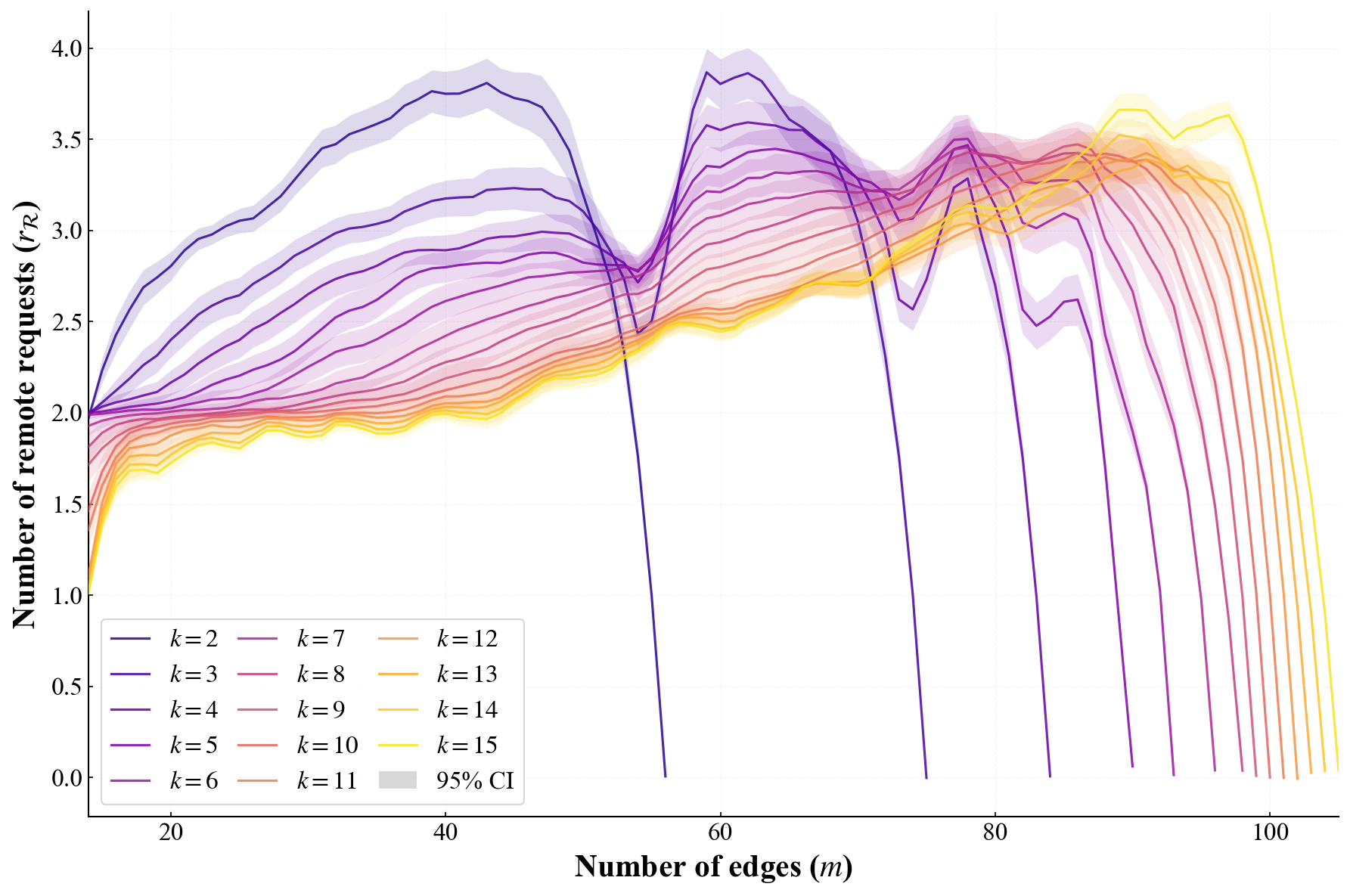}%
        \label{fig:05.1}
    }
    \hfill
    \subfloat[Optimal and worst $k$ at each $m$]{%
        \includegraphics[width=0.5\linewidth]{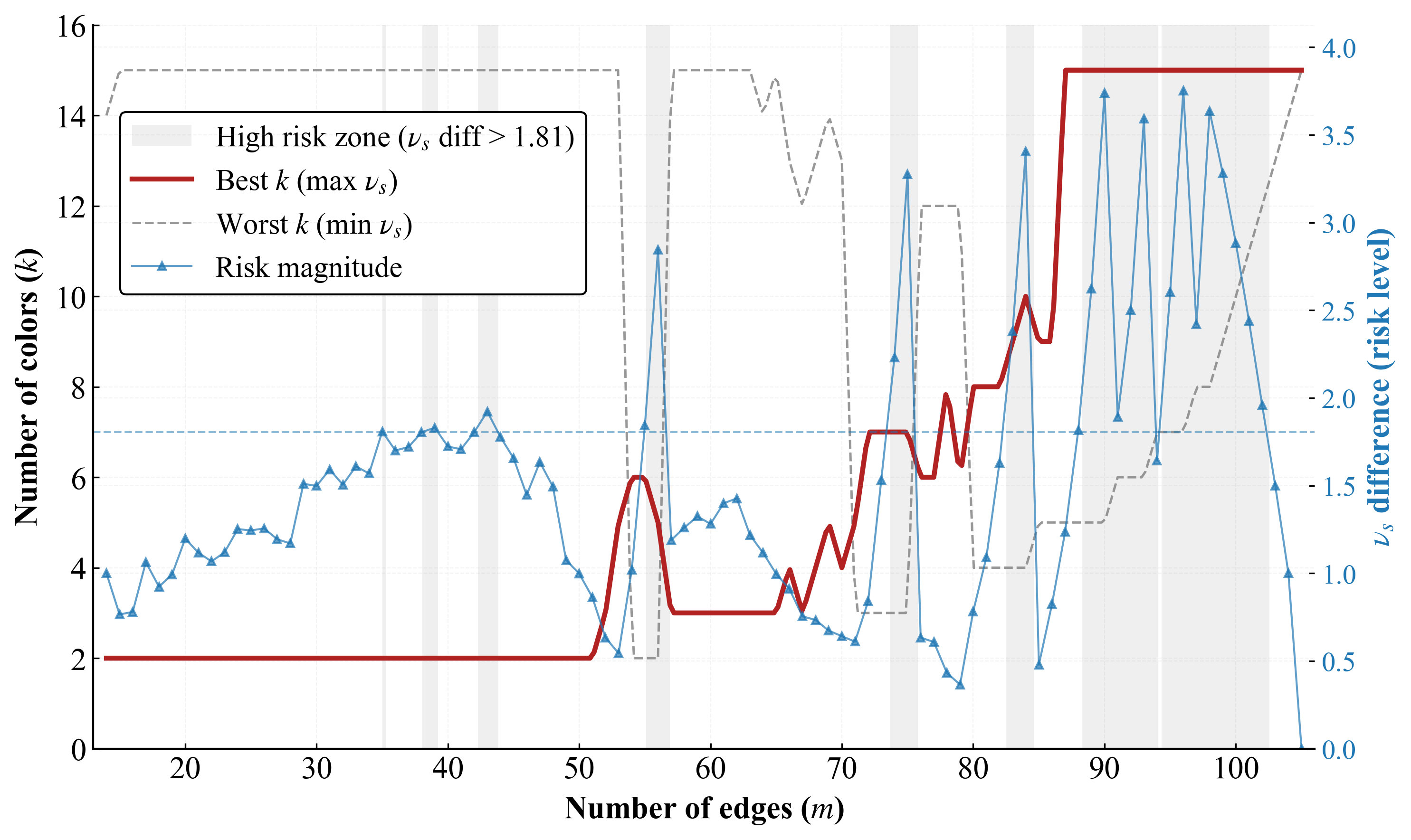}%
        \label{fig:05.2}
    }
    \caption{Network concurrency. (a) $\nu_s(\tilde G_k)$ averaged over instances with $\chi\le k$, with 95\% CIs. (b) Optimal and worst $k$ at each $m$. The shaded region marks the risk area, where $\Delta \nu_s \geq 1.81$.}
    \label{fig:05}
    \hrulefill 
\end{figure*}

\begin{obs}
    \label{ob:F}
    The above result highlights a fundamental trade-off for entanglement scheduling. Under our noise model, the fidelity $\mathcal{F}$ in~\eqref{eq:fidelity2_weight_bell} depends on both the weight $w$\footref{ft} -- determined by the graph topology -- and the number of control qubits $\dot{k}$, which is a direct function of $k$ and is set by the coloring. Consequently, for a fixed $G$, while a larger $k$ may enhance network concurrency and reconfiguration capacity, as shown in Sec.~\ref{sec:4.1} and \ref{sec:4.2}, it may also increase $\dot{k}$. 
    An increase in $\dot{k}$ entails a larger number of control qubits exposed to noise, whose errors accumulate multiplicatively via~\eqref{eq:fidelity2_weight_bell} independent of timing; if measurements are serialized, a larger $\dot{k}$ can also lengthen the operation time $t$ and compounds the dephasing penalty, whereas under parallel measurement the multiplicative term alone dominates.
\end{obs}

\section{Performance Evaluation}
\label{sec:5}

\noindent We simulate our protocols by using the $k$-colorable graph generation method in the NetworkX library.  
We evaluate the control-plane configuration metrics on graphs with $n=15$ vertices. This choice is deliberate to enable an exhaustive and statistically averaged exploration of the full $(\chi, m, k)$ design space. For each configuration, we sweep chromatic numbers $\chi$, edge densities $m$, admissible colorings $k$, and 100 random graph instances, thereby obtaining an exact characterization of how the coloring parameter $k$ reshapes the concurrency-capacity-fidelity trade-off. This requires the evaluation of exact graph invariants, including maximum induced matching, over the full coloring space. The resulting analysis provides a structural benchmark for the control-plane trade-off induced by $k$, on top of which scalable online k-selection can be developed using approximate or heuristic estimators. For each initial chromatic number $\chi \in [2,15]$, we determine the admissible range of $m$: 
\begin{equation}
    \label{eq:mk}
    \max \big(n-1, \binom{\chi}{2} \big) \leq m \leq T(n, \chi),
\end{equation}
with $T(n,\chi)$ is Turàn number, i.e., the number of edges in the optimal balanced $k$-partition graph with $k=\chi$.

\subsection{Network concurrency}
\label{sec:5.1}

We first examine how the colouring number $k$ affects the remote request concurrency $r_{\mathcal{R}}^\ell$, computed as the maximum induced matching number $\nu_s(\tilde{G}_k)$ of the complement inter-graph in Lem.~\ref{lem:re-tilde}. On each generated graph, $\nu_s(\tilde{G}_k)$ is computed for every $k \in [\chi, n]$, then averaged over the 100 random instances per $(n,m)$ pair with $95\%$ confidence intervals.


For each pair $(m,k)$, we average $\nu_s(\tilde{G}_k)$ over all $\chi \leq k$ that admit the given $k$, yielding Fig.~\ref{fig:05.1}. There are two features standing out. First, for every fixed $k$, the concurrency follows a non-monotonic trajectory as $m$ increases: it rises gradually to a peak and then undergoes a sharp decline. This reflects the fundamental trade-off identified in Sec.~\ref{sec:4.1} -- as the graph becomes denser, fewer complement edges remain, eventually suppressing $r_{\mathcal{R}}^\ell$. Second, the relative advantage of different $k$ values flips across the range of $m$. When the graph is sparse, small $k$ gives higher concurrency; when the graph is dense, large $k$ gives higher concurrency. 
Per-$\chi$ results and a supplementary sweep over $n\in\{6,9,12,15\}$ (both omitted for space) show that this crossover between small and large $k$ persists across $\chi$ and scales.
The switch happens roughly where the concurrency reaches its maximum.


As discussed in Sec.~\ref{sec:1.1}, we compare within the graph-coloring paradigm~\cite{CheCacCal-26,CheCacCal-26-2}, since the trade-off against conventional multi-hop routing and entanglement swapping -- the paradigm assumed by request-level scheduling~\cite{CicConPas-21,NiHoCla-25} -- is already characterized in Sec.~V of~\cite{CheCacCal-26-2}.
Prior work in this paradigm evaluates concurrency only under a fixed coloring, either restricted to sparse/dense regimes of a single $k$~\cite{CheCacCal-26-2} or to a specific coloring number~\cite{CheCacCal-26}; as Fig.~\ref{fig:05.1} shows, this corresponds to isolated slices of the $(m, k)$ design space explored here, leaving the systematic $k$-dependence unresolved.


The aggregated data also reveal, for each $m$, the best and worst choice of $k$. Fig.~\ref{fig:05.2} plots these optimal and worst $k$ values together with their concurrency difference $\Delta\nu_s = \nu_s^{\max} - \nu_s^{\min}$. We define the risk region as $\Delta\nu_s$ exceeding the 75th percentile ($\approx 1.81$ pairs) of the observed distribution across all $(m,k)$. In this regime, choosing an appropriate $k$ yields a gain of $3$--$4$ EPR pairs over a poor choice.

\subsection{Reconfiguration Capacity}
\label{sec:5.2}

\begin{figure}[t]
    \centering
    \subfloat[Reconfiguration capacity: 95$\%$ CIs for $\tilde{m}$, aggregated across all $\chi$]{%
        \includegraphics[width=0.50\linewidth]{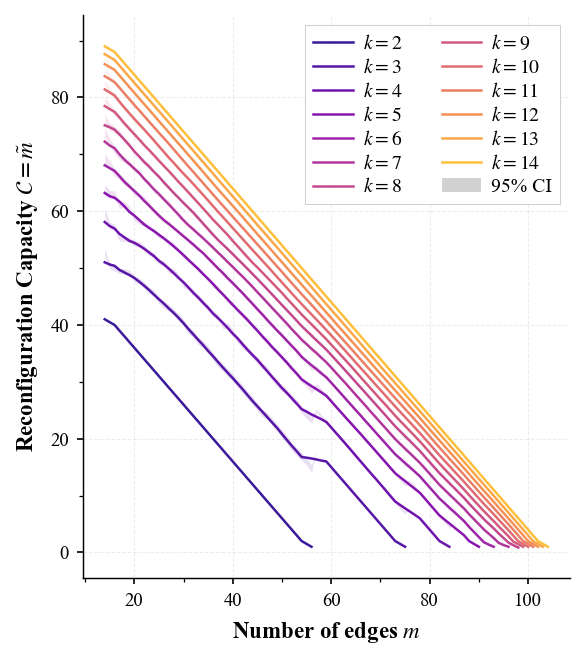}%
        \label{fig:tildemtotal}
    }
    \hfill
    \subfloat[Marginal capacity gain $\Delta\tilde{m}(k)$, grouped by $k$ range.]{%
        \includegraphics[width=0.45\linewidth]{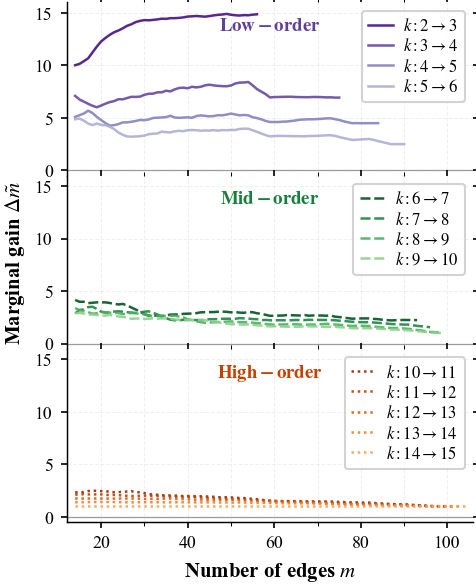}%
        \label{fig:deltatildem}
    }
    \caption{Reconfiguration capacity and its marginal gain. (a) For each $m$, reconfiguration capacity $\mathcal{C}(\ket{G_k})=\tilde{m}(k)$ are averaged over all $\chi \leq k$. (b) Marginal gain $\Delta\tilde{m}(k) = \tilde{m}(k+1)-\tilde{m}(k)$, grouped into low-, mid-, and high-order transitions.}
    \label{fig:Dtildem}
    \hrulefill
\end{figure}

We now turn to the reconfiguration capacity $\mathcal{C}$, which counts the total number of remote entanglement connections available under a given $k$-colouring. The analytical expression~\eqref{eq:prop:ctildem} shows that $\tilde{m}$ grows with $k$ and decreases with $m$, since denser entanglement graphs leave fewer missing edges to be captured by the complement inter-graph.
Fig.~\ref{fig:tildemtotal} confirms this across all simulated topologies: for every $k$, $\tilde{m}_k$ declines approximately linearly with $m$, and for every $m$, larger $k$ yields higher capacity.
These trends are fully consistent with~\eqref{eq:prop:ctildem}.

From the perspective of control plane, each additional colour class requires extra control overhead in the MEC procedure, so the \emph{marginal} gain $\Delta\tilde{m}(k)$:
\begin{equation}
    \label{eq:deltam}
    \Delta\tilde{m}(k) = \tilde{m}(k+1) - \tilde{m}(k)
\end{equation}
matters more than the absolute capacity. Fig.~\ref{fig:deltatildem} partitions the colour transitions into low-, mid-, and high-order groups, revealing three distinct regimes. In the low-order group, $\Delta\tilde{m}$ is structurally prominent and increases with edge density; notably, the $k:2\rightarrow 3$ transition rises from approximately $10$ to $15$, indicating that early color refinements expose more complement edges in denser graphs. Conversely, the mid-order group exhibits a qualitative shift, characterized by a gentle decline in $\Delta\tilde{m}$ and tighter clustering of the curves. Finally, in the high-order group, all curves monotonically converge toward $\Delta\tilde{m} \approx 1$ as $m$ increases. This robust asymptotic behavior signifies system saturation, where the majority of exploitable structural connections have already been realized, rendering further color refinements largely diminishing in return. Notably, this diminishing-return pattern concerns capacity only; as shown in Sec.~\ref{sec:5.1}, concurrency can still benefit from larger $k$ in dense graphs. The choice of $k$ involves a trade-off between the two metrics, which we revisit in Sec.~\ref{sec:6}.

\subsection{Fidelity}
\label{sec:5.3}

\begin{figure}[t]
    \centering
    \subfloat[Best-case topology ($\sum w_i=0$)]{%
        \includegraphics[width=0.95\linewidth]{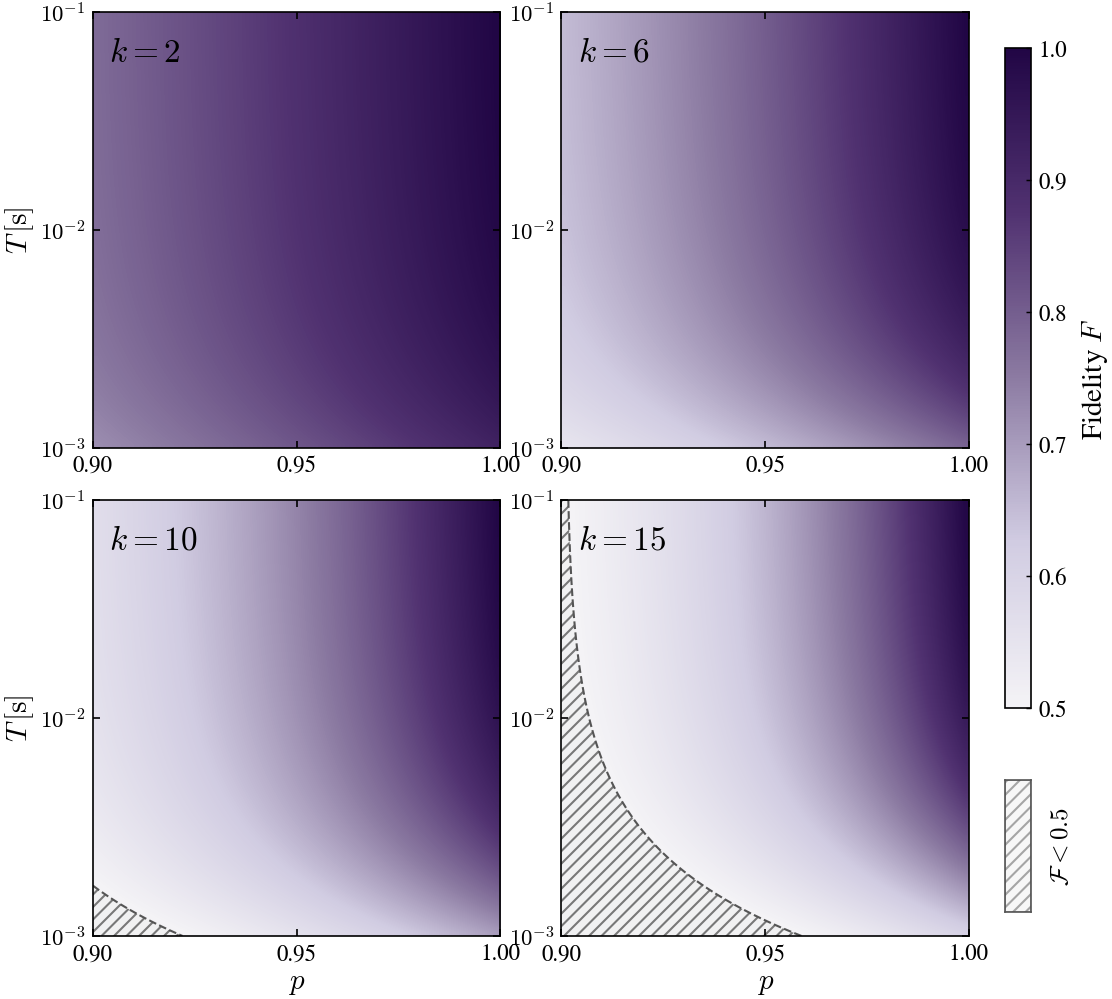}%
        \label{fig:Fidelitybest}
    }
    \hfill
    \subfloat[Worst-case topology ($\sum w_i=n-2$)]{%
        \includegraphics[width=0.95\linewidth]{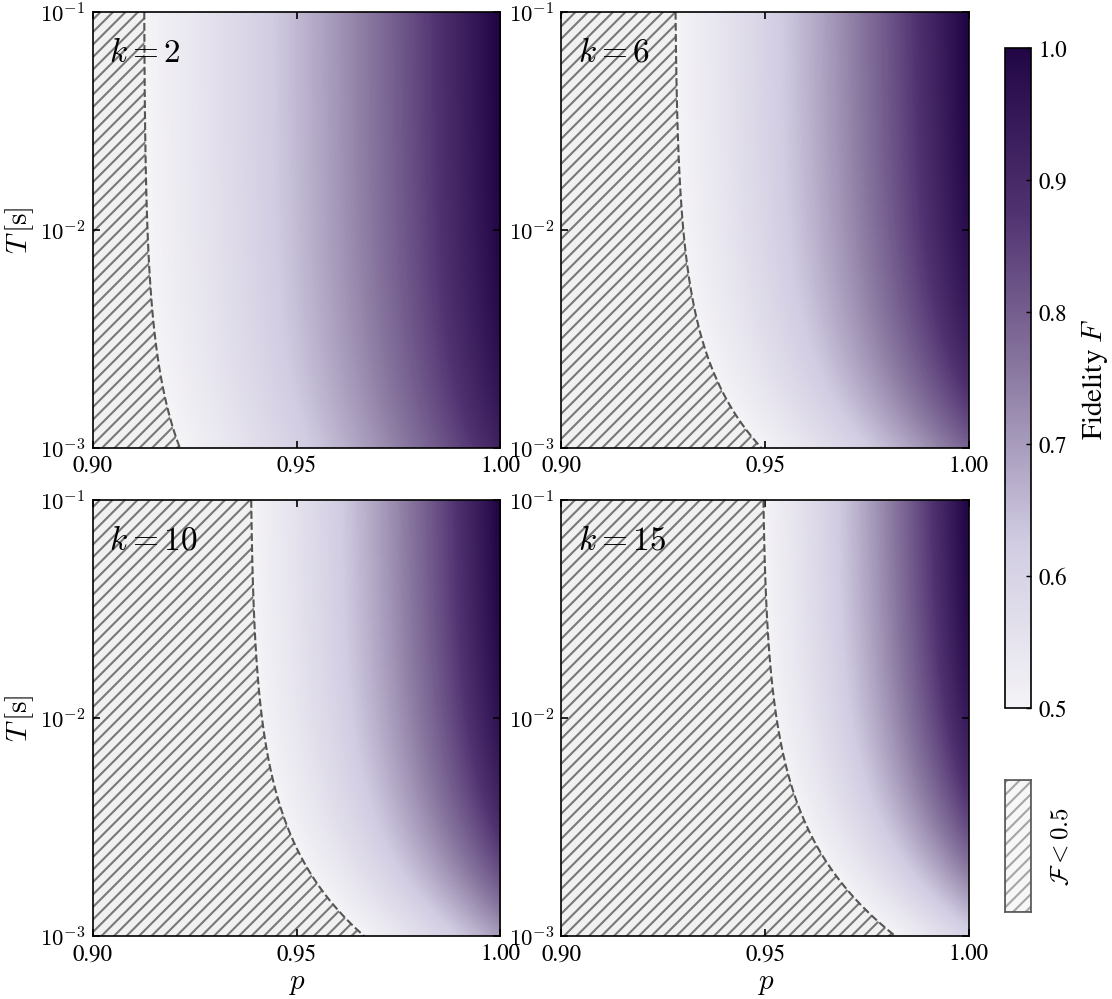}%
        \label{fig:Fidelityworst}
    }
    \caption{Fidelity $\mathcal{F}$ of the final Bell pair as a function of the depolarizing parameter $p$ and memory dephasing time $T$ for $k \in \{2, 6, 10, 15\}$ -- representing minimum, two intermediate values ($k= 6, 10$), and maximum coloring scales -- in the best-case topology ($\sum w_i=0$) and worst-case topology ($\sum w_i=n-2$) scenarios. The striped area denotes fidelity below 0.5.}
    \label{fig:Fidelity}
    \hrulefill
\end{figure}

We evaluate the fidelity model of Sec.~\ref{sec:4.3} via noise-aware simulations subjecting all qubits to the composite noise channel $\mathcal{E} = \mathcal{D} \circ \mathcal{Z}$, with NSF~\cite{MorDur-23} computing the Bell-pair fidelity for each $k \in [2, 15]$. Classical information propagates at the speed of light in optical fiber ($2 \times 10^8$ m/s); each node requires $1\,\mu$s per measurement. The distance between any two controllers is fixed at $15$ km, with target network nodes $s$ and $d$ placed $1$ km from $c_s$ and $c_d$. The depolarizing parameter $p$ and dephasing time $T$ vary over $p\in[0.90, 1]$, $T\in[1, 100]$ ms. We assume all qubits are measured in parallel, coordinated via classical signals broadcast from the target node $s$. All parameters and physical assumptions follow~\cite{MorWalDur-25}; likewise, each simulation considers a single Bell-pair request.


As noted in Obs.~\ref{ob:F}, $\mathcal{F}$ depends on both $w$\footref{ft} -- determined by topology -- and $\dot{k}$, which is a direct function of $k$ and is set by the coloring. To the best of our knowledge, no directly comparable fidelity study isolates this $k$-dependence for general topologies: Refs.~\cite{MorWalDur-25,MorDur-23,MorDur-24} examine the impact of measurement sequences and noise weights on a single target EPR pair across representative topologies, while~\cite{MazPelCac-26} studies the best- and worst-case fidelity of multiple pairs on the same topology. The topological contribution $\sum w$ is studied in depth in~\cite{MorDur-24,MorWalDur-25}, where its distribution over general random topologies is shown to be computationally demanding to characterize in full. We therefore focus on two extreme regimes of $\sum w$, which bracket the outer envelope of achievable fidelity, and study the $k$-dependence within these bounds. Fig.~\ref{fig:Fidelity} shows $\mathcal{F}$ as a function of $p$ and $T$ for $k=2$ (minimum), $k=15$ (maximum, $k=n$), and intermediate parameters $k=6, 10$. Striped regions mark $\mathcal{F}<0.5$, the threshold for useful entanglement distillation~\cite{BenBraPop-96}.

Under the best-case topology ($\sum w_i=0$), high-fidelity regions ($\mathcal{F}>0.9$) dominate at small scales and contract only marginally up to $k=15$, where the multiplicative error from the $\dot{k}$ product in~\eqref{eq:fidelity2_weight_bell} pushes $\mathcal{F}$ below $0.5$ at short dephasing times ($T\sim 1\,\text{ms}$). In the worst-case topology ($\sum_i w_i = n-2$, i.e., all non-target node qubits contribute, cf. App.~\ref{app:weight_k}), fidelity is severely suppressed across all scales. The $\mathcal{F}=0.5$ contour shifts rightward with increasing $k$, from $p\approx 0.92$ at $k=2$ to $p\in[0.95,0.98]$ at $k=15$, directly reflecting Prop.~\ref{prop:noise2_maps}: a larger $k$ increases $\dot{k}$, whose errors accumulate multiplicatively through the product term in~\eqref{eq:fidelity2_weight_bell}. Consequently, selecting a larger $k$ to improve network concurrency or reconfiguration capacity imposes stricter demands on qubit coherence times and fidelities.

\begin{table*}[t]
\centering
\caption{Elements of the noise map of $a$ before, $\mathcal{E}_a\rho$, and after, $\tilde{\mathcal{E}}_a\rho'=\tilde{\mathcal{E}}_aM \rho M^{\dagger}=M\mathcal{E}_a \rho M^{\dagger}$, an ordered sequence of local $Z$-measurement on node qubits $\{\mathbf{v}_3, \dots, \mathbf{v}_n\}$ and $X$-measurement on control qubits $\{c_s, c_d, \mathbf{c}_3, \dots, \mathbf{c}_{\dot{k}}\}$ of graph state $\ket{\mathit{C}_{\dot{k}}G}$. For $\mathbf{v}_i$, the exponents are $\alpha, \beta \in \{0,1\}$, determined by the adjacency of $\mathbf{v}_i$ to $s, d, c_s$ and $c_d$.}
\begin{tabular}{c c c c c c c c}
\toprule
\multirow{2}{*}{Elements of $\mathcal{E}_a \rho$} & \multirow{2}{*}{} & \multicolumn{6}{c}{Elements of $\tilde{\mathcal{E}}_a \rho'$} \\
\cline{3-8}
& & $a = s$ & $a = d$ & $a = \mathbf{v}_i$ & $a=c_s$ & $a=c_d$ & $a=\mathbf{c}_i$ \\
\midrule
$\rho$ & $\mapsto$ & $\rho'$ & $\rho'$ & $\rho'$ & $\rho'$ & $\rho'$ & $\rho'$ \\
$Z_a\rho Z_a$ & $\mapsto$ & $Z_s \rho' Z_s$ & $Z_d \rho' Z_d$ & $ \rho'$ & $Z_d \rho' Z_d$ & $Z_s \rho' Z_s$ & $Z_sZ_d \rho' Z_sZ_d$ \\
$Z_{N_a} \rho Z_{N_a}$ & $\mapsto$ & $Z_d \rho' Z_d$ & $Z_s \rho' Z_s$ & $Z_s^{\alpha}Z_d^{\beta} \rho' Z_s^{\alpha}Z_d^{\beta}$ & $\rho'$ & $\rho'$ & $\rho'$ \\
$Z_aZ_{N_a} \rho Z_aZ_{N_a}$ & $\mapsto$ & $Z_sZ_d \rho' Z_sZ_d$ & $Z_sZ_d \rho' Z_sZ_d$ & $Z_s^{\alpha}Z_d^{\beta} \rho' Z_s^{\alpha}Z_d^{\beta}$ & $Z_d \rho' Z_d$ & $Z_s \rho' Z_s$ & $Z_sZ_d \rho' Z_sZ_d$ \\
\bottomrule
\label{tab:noise_map1}
\end{tabular}
\end{table*}

\section{Conclusion}
\label{sec:6}

This paper introduced graph coloring as a control-plane primitive for configuring the entanglement resource in quantum networks, prior to and independent of any request-level scheduling decision. By partitioning network nodes into $k$ independent color classes and leveraging Multipartite Entanglement Complementation, we showed how the single control-plane parameter $k$ simultaneously governs three structural properties of the configured resource: network concurrency, reconfiguration capacity, and fidelity.
The results reveal a fundamental three-way trade-off with no universally optimal $k$. Sparse graphs favor $k$ near the chromatic number $\chi(G)$ for higher concurrency; dense graphs demand large $k$ for concurrency but incur fidelity penalties; reconfiguration capacity always benefits from larger $k$, but the gains saturate quickly. The appropriate configuration therefore depends on the network's topology density, noise conditions, and the scheduling priorities. These priorities are external to, and downstream of, the control-plane decision characterized here.

These findings establish a principled foundation for dynamic $k$-selection at the control plane. Future work will turn the structural characterization developed here into online control-plane algorithms, replacing exact induced-matching computation with scalable heuristic or approximation-based schemes that jointly select $k$ and the corresponding coloring under time-varying request patterns. A further direction is to extend the analysis to probabilistic entanglement generation over stochastic links.


\begin{appendices}

\section{PROOF OF PROPOSITION~\ref{prop:noise2_maps}}
\label{app:weight_k}
We prove the result for a Bell pair requested between target   nodes $s$ and $d$. The fidelity is computed after $Z$-measurement on all non-target   nodes $\mathbf{v}_3,\dots,\mathbf{v}_n$ and 
$X$-measurements on all controllers $c_s,c_d, \mathbf{c}_3, \dots, \mathbf{c}_{\dot{k}}$, given that all nodes are subject to the composite noise channel $\mathcal{E}=\mathcal{D} \circ \mathcal{Z}$.

By NSF~\cite{MorDur-23}, the depolarizing Pauli noise maps of~\eqref{eq:depolarizing} can be computed:
\begin{equation}
    \label{eq:D_a}
    \mathcal{D}_{{a}}\rho = p\rho + \frac{1-p}{4} \sum^1_{\alpha, \beta=0} \left( Z_{a}^\alpha Z_{N_{a}}^\beta \right) \rho \left( Z_{a}^\alpha Z_{N_{a}}^\beta \right),
\end{equation}
where $N_a$ denotes the set of neighbors of qubit $a$ in the graph and $Z_{N_a}= \prod_{b \in N_a}Z_{b}$.

Substituting into~\eqref{eq:dephasing}, the composite noise map $\mathcal{E}_a\rho=\mathcal{D}_a\mathcal{Z}_a\rho$ expands to:
\begin{align}    
    \label{eq:E_a}
    \mathcal{E}_{{a}}\rho &= p\mathcal{Z}\rho + \frac{1 - p}{4} \sum^1_{\alpha, \beta=0} \left( Z_{a}^\alpha Z_{N_{a}}^\beta \right) \mathcal{Z}\rho \left( Z_{a}^\alpha Z_{N_{a}}^\beta \right) \nonumber \\
    &=\left[ p(1 - q_a)+\frac{1-p}{4} \right] \rho + \left[ pq_a+\frac{1-p}{4} \right] Z_a \rho Z_a \nonumber \\
    &+ \frac{1-p}{4} Z_{N_{a}} \rho Z_{N_{a}} + \frac{1-p}{4} Z_a Z_{N_{a}} \rho Z_a Z_{N_{a}}.
\end{align}

The ordered Pauli measurement sequence can be $M=\{L_{z,\pm}^{(\mathbf{v}_3)}, \ldots, L_{z,\pm}^{(\mathbf{v}_n)}, L_{x,\pm}^{(c_s)}, L_{x,\pm}^{(c_d)}, L_{x,\pm}^{(\mathbf{c}_3)}, \ldots, L_{x,\pm}^{(\mathbf{c}_{\dot{k}})}\}$. 
The update noise  $\tilde{\mathcal{E}}_a$ corresponds to the one after the ordered  measurement sequence $M$ on a graph state with initial noise operator $\mathcal{E}_a$, such that $\tilde{\mathcal{E}}_aM \rho M^{\dagger}=M\mathcal{E}_a \rho M^{\dagger}$. Tab.~\ref{tab:noise_map1} summarizes how each element of $\mathcal{E}_a$ transforms under $M$, giving the final noise maps for all qubit types.

\textbf{Target node qubits $s$ and $d$.} From Tab.~\ref{tab:noise_map1} and collecting the coefficients from~\eqref{eq:E_a}, we obtain:
\begin{align}
    \label{eq:E_s}
    \tilde{\mathcal{E}}_{s}\rho' &=\left[ p(1 - q_s)+\frac{1-p}{4} \right] \rho' + \left[ pq_s+\frac{1-p}{4} \right] Z_s \rho' Z_s \nonumber \\
    &+ \frac{1-p}{4} Z_{d} \rho' Z_{d} + \frac{1-p}{4} Z_s Z_{d} \rho' Z_s Z_{d}.
\end{align}
and $\tilde{\mathcal{E}}_{d}\rho'$ follows by exchanging $s \leftrightarrow d$. Let $\tilde{p}_{s}=p(1-2q_{s})=p\cdot e^{-t/{T_{s}}}$ and $\tilde{p}_{d}=p(1-2q_{d})=p\cdot e^{-t/{T_{d}}}$.

\textbf{Non-target node qubits $\mathbf{v}_i$.} For $\mathbf{v}_i \in \{\mathbf{v}_3,\dots,\mathbf{v}_n\}$, its nontrivial final noise maps can only take three forms:  
\begin{align}    
    \label{eq:E_valpha}
    \tilde{\mathcal{E}}_{\alpha}\rho' &=\frac{1+p}{2}  \rho' +  \frac{1-p}{2}  Z_sZ_d \rho' Z_sZ_d,  \\
    \label{eq:E_vbeta}
    \tilde{\mathcal{E}}_{\beta}\rho' & = \frac{1+p}{2}  \rho' +  \frac{1-p}{2}  Z_s \rho' Z_s, \\
    \label{eq:E_vgamma}
    \tilde{\mathcal{E}}_{\gamma}\rho' &=\frac{1+p}{2}  \rho' +  \frac{1-p}{2}  Z_d \rho' Z_d.
\end{align}

Following~\cite{MorDur-23}, we define the weight vector $\pmb{w} = (w_{\alpha},w_{\beta},w_{\gamma})$, where each component corresponds to the number of times each final noise map $\tilde{\mathcal{E}}_{\alpha},\tilde{\mathcal{E}}_{\beta}$ or $\tilde{\mathcal{E}}_{\gamma}$ is applied.

\textbf{Control qubits $\{c_s, c_d, \mathbf{c}_3, \dots, \mathbf{c}_{\dot{k}}\}$.} Similarly, applying Tab.~\ref{tab:noise_map1} to the control qubits yields:
\begin{equation}
    \label{eq:E_cs}
    \tilde{\mathcal{E}}_{c_s}\rho' =\left[ p(1 - q_{c_s})+\frac{1-p}{2} \right] \rho' + \left[ pq_{c_s}+\frac{1-p}{2} \right] Z_d \rho' Z_d,
\end{equation}
and $\tilde{\mathcal{E}}_{c_d}\rho'$  follows by exchanging $s \leftrightarrow d$, $c_s \leftrightarrow c_d$.
\begin{align}    
    \label{eq:E_ci}
    \tilde{\mathcal{E}}_{\mathbf{c}_i}\rho' &=\left[ p(1 - q_{\mathbf{c}_i})+\frac{1-p}{2} \right] \rho' \nonumber \\
    &+ \left[ pq_{\mathbf{c}_i}+\frac{1-p}{2} \right] Z_sZ_d \rho' Z_sZ_d, \; \text{with} \; 3\le i \le \dot{k}.
\end{align}
Let $\tilde{p}_{a}=1-2\left[ pq_{a}+\frac{1-p}{2} \right]=p\cdot e^{-t/{T_{a}}}$, for $a \in \{c_s, c_d, \mathbf{c}_3, \dots, \mathbf{c}_{\dot{k}}\}$. 

\textbf{Fidelity of the final Bell pair.} Using the updated noise maps~\eqref{eq:E_s}--\eqref{eq:E_ci} and the fidelity formula for Bell pairs under NSF~\cite{MorDur-24}, we obtain exactly~\eqref{eq:fidelity2_weight_bell}.

\end{appendices}

\bibliographystyle{IEEEtran}
\bibliography{biblio.bib}

@article{BenBraPop-96,
	title={Purification of noisy entanglement and faithful teleportation via noisy channels},
	author={Bennett, Charles H and Brassard, Gilles and Popescu, Sandu and others},
	journal = {Phys. Rev. Lett.},
	volume={76},
	number={5},
	pages={722},
	year={1996},
	publisher={APS}
}

@article {WehElkHan-18,
	author = {Wehner, Stephanie and Elkouss, David and Hanson, Ronald},
	title = {{Quantum Internet: a Vision for the Road Ahead}},
	volume = {362},
	number = {6412},
	year = {2018},
	publisher = {American Association for the Advancement of Science},
	journal = {Science}
}

@inproceedings{KozWeh-19,
	title={Towards large-scale quantum networks},
	author={Kozlowski, Wojciech and Wehner, Stephanie},
	booktitle={Proc. of ACM NANOCOM '19},
	pages={1--7},
	year={2019}
}

@article{DahHelWeh-20,
  title={How to transform graph states using single-qubit operations: computational complexity and algorithms},
  author={Dahlberg, Axel and Helsen, Jonas and Wehner, Stephanie},
  journal={Quantum Science and Technology},
  volume={5},
  number={4},
  year={2020}
}

@article{CicConPas-21,
	title={Request scheduling in quantum networks},
	author={Cicconetti, Claudio and Conti, Marco and Passarella, Andrea},
	journal={IEEE Transactions on Quantum Engineering},
	volume={2},
	pages={2--17},
	year={2021},
	publisher={IEEE}
}

@article{IllCalMan-22,
    title={Quantum Internet Protocol Stack: a Comprehensive Survey},
    author={Illiano, Jessica and Caleffi, Marcello and Manzalini, Antonio and Cacciapuoti, Angela Sara},
    journal={Computer Networks},
    volume={213},
    year={2022}
}

@misc{KozWehVan-23,
    series =    {Request for Comments},
    number =    9340,
    howpublished =  {RFC 9340},
    publisher = {RFC Editor},
    doi =       {10.17487/RFC9340},        author =    {Wojciech Kozlowski and Stephanie Wehner and Rodney Van Meter and Bruno Rijsman and Angela Sara Cacciapuoti and Marcello Caleffi and Shota Nagayama},
    title =     {{Architectural Principles for a Quantum Internet}},
    pagetotal = 37,
    year =      2023,
    month =     mar
}

@article{HahPapEis-19,
  title={Quantum network routing and local complementation},
  author={Hahn, Frederik and Pappa, A and Eisert, Jens},
  journal={npj Quantum Information},
  volume={5},
  number={1},
  pages={76},
  year={2019},
  publisher={Nature Publishing Group UK London}
}

@article{MorDur-24,
  title={Influence of noise in entanglement-based quantum networks},
  author={Mor-Ruiz, Maria Flors and D{\"u}r, Wolfgang},
  journal={IEEE Journal on Selected Areas in Communications},
  year={2024},
  volume={42},
  number={7},
  pages={1793-1807}
}

@article{CheIllCac-24,
  title={Entanglement-Based Artificial Topology: Neighboring Remote Network Nodes},
  author={Si-Yi Chen and Jessica Illiano and Angela Sara Cacciapuoti and Marcello Caleffi},
  journal={IEEE OJ-COMS},
  year={2025},
  volume={6},
  pages={2220-2238}
}

@article{ManPat-23,
  title = {Multiparty entanglement routing in quantum networks},
  author = {Mannalath, Vaisakh and Pathak, Anirban},
  journal = {Phys. Rev. A},
  volume = {108},
  issue = {6},
  pages = {062614},
  numpages = {15},
  year = {2023},
  month = {Dec},
  publisher = {American Physical Society},
  doi = {10.1103/PhysRevA.108.062614}
}

@ARTICLE{CacCalTaf-20,	
	author={Cacciapuoti, Angela Sara and Caleffi, Marcello and Tafuri, Francesco and Cataliotti, Francesco Saverio and Gherardini, Stefano and Bianchi, Giuseppe},	
	journal={IEEE Network},	
	title={Quantum Internet: Networking Challenges in Distributed Quantum Computing},	
	year={2020},	
	volume={34},	
	number={1},	
	pages={137-143},	
	doi={10.1109/MNET.001.1900092}
}

@inproceedings{CheIllCac-24-QCE,
  title={Scaling Quantum Networks: Inter-QLANs Artificial Connectivity},
  author={Chen, Si-Yi and Illiano, Jessica and Cacciapuoti, Angela Sara and Caleffi, Marcello},
  booktitle={2024 IEEE International Conference on Quantum Computing and Engineering},
  volume={1},
  pages={1980--1988},
  year={2024}
}

@incollection{HeiDurEis-06,
  title={Entanglement in graph states and its applications},
  author={Hein, Marc and D{\"u}r, Wolfgang and Eisert, Jens and Raussendorf, Robert and Van den Nest, Maarten and Briegel, H-J},
  booktitle={Quantum computers, algorithms and chaos},
  pages={115--218},
  year={2006},
  publisher={IOS Press}
}

@article{CheCacCal-25-QCE,
  title={Polynomial-time Extraction of Entanglement Resources},
  author={Chen, Si-Yi and Cacciapuoti, Angela Sara and Caleffi, Marcello},
  journal={2025 IEEE International Conference on Quantum Computing and Engineering (QCE)},
  year={2025}
}

@article{CalCac-26,
  title={Quantum internet architecture: unlocking quantum-native routing via quantum addressing},
  author={Caleffi, Marcello and Cacciapuoti, Angela Sara},
  journal={IEEE Transactions on Communications},
  year={2026},
  publisher={IEEE}
}

@article{CheCacCal-26,
    author = "Chen, Si-Yi and Cacciapuoti, Angela Sara and Caleffi, Marcello",
    title = "{On the Efficient Extraction of Entangled Resources}",
    journal={IEEE Transactions on Communications},
    doi = "10.1109/TCOMM.2025.3650374",
    month = "4",
    year = "2025"
}

@article{CheCacCal-26-2,
      title={Quantum Routing Beyond Pathfinding: Multipartite Entanglement Complementation}, 
      author={Si-Yi Chen and Angela Sara Cacciapuoti and Marcello Caleffi},
      year={2026},
      eprint={2604.13834}, 
      journal = {arXiv e-prints}
}

@techreport{CacCalIll-25,
    number =    {draft-cacciapuoti-qirg-quantum-native-architecture-00},
    type =      {Internet-Draft},
    institution =   {Internet Engineering Task Force},
    publisher = {Internet Engineering Task Force},
    note =      {Work in Progress},
    url =       {https://datatracker.ietf.org/doc/draft-cacciapuoti-qirg-quantum-native-architecture/00/},
    author =    {Angela Sara Cacciapuoti and Marcello Caleffi and Jessica Illiano and C. De Risi},
    title =     {{Quantum-Native Architectural Tenets and Philosophy for the Quantum Internet}},
    pagetotal = 14,
    year =      2025,
    month =     nov,
    day =       14
}

@inproceedings{NiHoCla-25,
  title={Entanglement request scheduling in quantum networks using deep q-network},
  author={Ni, Gongyu and Ho, Lester and Claussen, Holger},
  booktitle={ICC 2025-IEEE International Conference on Communications},
  pages={4603--4608},
  year={2025},
  organization={IEEE}
}

@article{WangLiXue-23,
  title={An efficient scheduling scheme of swapping and purification operations for end-to-end entanglement distribution in quantum networks},
  author={Wang, Zhaoying and Li, Jian and Xue, Kaiping and Wei, David SL and Li, Ruidong and Yu, Nenghai and Sun, Qibin and Lu, Jun},
  journal={IEEE Transactions on Network Science and Engineering},
  volume={11},
  number={1},
  pages={380--391},
  year={2023},
  publisher={IEEE}
}

@article{VisDiaKau-25,
  title={Entanglement request scheduling in quantum datacenter networks},
  author={Vista, Francesco and DiAdamo, Stephen and Kaur, Eneet and Shapourian, Hassan and Nejabati, Reza},
  journal={IEEE Network},
  volume={39},
  number={3},
  pages={188--195},
  year={2025},
  publisher={IEEE}
}

@inproceedings{ChaKauSes-24,
  title={Network operations scheduling for distributed quantum computing},
  author={Chandra, Nitish K and Kaur, Eneet and Seshadreesan, Kaushik P},
  booktitle={2024 IEEE 6th International Conference on Trust, Privacy and Security in Intelligent Systems, and Applications (TPS-ISA)},
  pages={506--515},
  year={2024},
  organization={IEEE}
}

@article{BeaJirGau-25,
  title={A modular quantum network architecture for integrating network scheduling with local program execution},
  author={Beauchamp, Thomas R and Jirovsk{\'a}, Hana and Gauthier, Scarlett and Wehner, Stephanie},
  journal={IEEE Transactions on Quantum Engineering},
  year={2025},
  publisher={IEEE}
}

@article{ElmGavMan-25,
  title = {Optimal scheduling of graph states via path decompositions},
  author = {Elman, Samuel J. and Gavriel, Jason and Mann, Ryan L.},
  journal = {Phys. Rev. A},
  volume = {111},
  issue = {1},
  pages = {012627},
  numpages = {4},
  year = {2025},
  month = {Jan},
  publisher = {American Physical Society},
  doi = {10.1103/PhysRevA.111.012627}
}

@article{MorDur-23,
  title={Noisy stabilizer formalism},
  author={Mor-Ruiz, Maria Flors and D{\"u}r, Wolfgang},
  journal={Physical Review A},
  volume={107},
  number={3},
  pages={032424},
  year={2023},
  publisher={APS}
}

@article{MorWalDur-25,
  title={Imperfect quantum networks with tailored resource states},
  author={Mor-Ruiz, Maria Flors and Walln{\"o}fer, Julius and D{\"u}r, Wolfgang},
  journal={Quantum},
  volume={9},
  pages={1605},
  year={2025}
}

@article{MazPelCac-26,
    author = "Mazza, Francesco and Pellitteri, Claudio and Cacciapuoti, Angela Sara and Caleffi, Marcello",
    title = "{A Resource-Driven Framework for Configurable Entanglement in Quantum Networks}",
    eprint = "2605.15029",
    journal = {arXiv e-prints},
    primaryClass = "quant-ph",
    month = "5",
    year = "2026"
}

@techreport{DieVicBla-26,
    number =    {draft-irtf-qirg-qi-multiplane-arch-02},
    type =      {Internet-Draft},
    institution =   {Internet Engineering Task Force},
    publisher = {Internet Engineering Task Force},
    note =      {Work in Progress},
    url =       {https://datatracker.ietf.org/doc/draft-irtf-qirg-qi-multiplane-arch/02/},
    author =    {Diego Lopez and Vicente Martin and Blanca Lopez and Luis M. Contreras and Chathura Sarathchandra},
    title =     {{A Multiplane Architecture Proposal for the Quantum Internet}},
    pagetotal = 45,
    year =      2026,
    month =     jul,
    day =       3,
}

@incollection{DahSkrCoo-19,
  title={A link layer protocol for quantum networks},
  author={Dahlberg, Axel and Skrzypczyk, Matthew and Coopmans, Tim and Wubben, Leon and Rozp{\k{e}}dek, Filip and Pompili, Matteo and Stolk, Arian and Pawe{\l}czak, Przemys{\l}aw and Knegjens, Robert and de Oliveira Filho, Julio and others},
  booktitle={Proceedings of the ACM special interest group on data communication},
  pages={159--173},
  year={2019}
}

@INPROCEEDINGS{YuPerPhi-25,
  author={Yu, Se-Young and Perego, Elia and Phillips, Justin and Cheah, You-Wei and Umesh, Prathwiraj and Gao, Guangqi and Liu, Jiarui and others},
  booktitle={2025 IEEE International Conference on Quantum Computing and Engineering (QCE)}, 
  title={A Two-Level Control Framework for Quantum Networks}, 
  year={2025},
  volume={01},
  number={},
  pages={1302-1311}
}

@book{Van-14,
  title={Quantum networking},
  author={Van Meter, Rodney},
  year={2014},
  publisher={John Wiley \& Sons}
}

@article{DelIulVan-25,
  title={An operating system for executing applications on quantum network nodes},
  author={Delle Donne, Carlo and Iuliano, Mariagrazia and van der Vecht, Bart and Ferreira, Guilherme Maciel and Jirovsk{\'a}, Hana and van der Steenhoven, Thom JW and Dahlberg, Axel and Skrzypczyk, Matthew and Fioretto, Dario and Teller, Markus and others},
  journal={Nature},
  volume={639},
  number={8054},
  pages={321--328},
  year={2025},
  publisher={Nature Publishing Group UK London}
}

@article{OrlFinGor-08,
  title={Approximability results for the maximum and minimum maximal induced matching problems},
  author={Orlovich, Yury and Finke, Gerd and Gordon, Valery and Zverovich, Igor},
  journal={Discrete Optimization},
  volume={5},
  number={3},
  pages={584--593},
  year={2008},
  publisher={Elsevier}
}

@article{DucManZit-05,
  title={On the approximability of the maximum induced matching problem},
  author={Duckworth, William and Manlove, David F and Zito, Michele},
  journal={Journal of Discrete Algorithms},
  volume={3},
  number={1},
  pages={79--91},
  year={2005},
  publisher={Elsevier}
}

\end{document}